\documentclass[aps,prl,reprint,superscriptaddress,longbibliography,nofootinbib]{revtex4-1}
\usepackage{amsmath,amssymb,bm,graphicx}
\usepackage{slashed,braket}
\usepackage{xcolor}
\usepackage[normalem]{ulem}
\usepackage[hidelinks]{hyperref}

\begin{document}

\title{Towards Next-to-Next-to-Next-to-Leading Order QCD Predictions
for~Deeply~Virtual~Compton~Scattering}
\author{Long-Bin Chen}
\email{chenlb@gzhu.edu.cn}
\affiliation{School of Physics and Materials Science, Guangzhou University, Guangzhou 510006, China}
\author{Yao Ji}
\email{yaoji@cuhk.edu.cn}
\affiliation{School of Science and Engineering, The Chinese University of Hong Kong, Shenzhen, Guangdong 518172, China}
\affiliation{South China Center for Particle and Nuclear Physics, Southern Center for Nuclear-Science Theory (SCNT), Institute of Modern Physics, Chinese Academy of Sciences, Huizhou 516000, China}
\author{Bo-Xuan Shi}
\email{shibx@pku.edu.cn}
\affiliation{Center for High Energy Physics, Peking University, 5 Yiheyuan Road, Beijing 100871, China}

\begin{abstract}
Deeply virtual Compton scattering stands as the golden channel for determining generalized parton distributions and imaging the inner structure of hadrons.
We provide its flavor-nonsinglet vector coefficient function at three loops, and perform phenomenological analysis at the next-to-next-to-next-to-leading order (${\rm N^3LO}$) to reveal the three-loop effect on the corresponding Compton form factors $\mathcal H$ and $\mathcal E$.
The analytic result is expressible in terms of harmonic polylogarithms with indices 0 and 1 only.
\end{abstract}
\maketitle

\emph{Introduction.}
Reconstructing the spatial distributions of quarks and gluons inside hadrons and understanding how nucleon spin emerges from these fundamental degrees of freedom constitute central goals of hadron and particle physics.
While inclusive deep-inelastic scattering (DIS) provides access to partons' longitudinal momentum distributions and elastic form factors imply hadrons' spatial structure, the generalized parton distributions (GPDs) incorporate these descriptions into a unified picture~\cite{Muller:1994ses,Ji:1996nm,Radyushkin:1996nd}, encoding much richer information about the inner dynamics of hadronic states.
For instance,
the GPDs' Mellin moments over the longitudinal momentum fraction $x$
determine the gauge-invariant hadron energy-momentum tensor in QCD, allowing us to quantify partons' angular momentum contributions to the hadron's spin~\cite{Ji:1996ek}.
Because of the nonforward nature of GPDs, to access them experimentally, it is necessary to resort to hard exclusive reactions, which underlie many theoretical, phenomenological, and experimental endeavors, see~\cite{Diehl:2003ny,Belitsky:2005qn} for an earlier account of this field and~\cite{Guo:2026swz} for up-to-date developments.

Among many exclusive reactions, the deeply virtual Compton scattering (DVCS), $\gamma^*(q)N(p)\to\gamma(q')N(p')$ with $q'^2=0$, in which the nucleon $N$ absorbs $\gamma^*(q)$ and emits $\gamma(q')$, plays a central role as it offers the cleanest probe for accessing the GPDs, as it minimizes the theoretical uncertainties, with the nucleon being the only hadronic state participating in the process.
At large photon virtuality $Q^2=-q^2$, the leading-power (LP) DVCS amplitude dominates, and it factorizes into a perturbatively calculable hard coefficient function (CF) and  GPDs~\cite{Radyushkin:1997ki,Ji:1998xh,Collins:1998be}.
Recent analysis also shows that the subleading-power DVCS amplitude with longitudinally polarized photons is also factorizable~\cite{Schoenleber:2024ihr} using the soft-collinear effective theory~\cite{Bauer:2000yr,Bauer:2000ew,Bauer:2001yt,Beneke:2002ph}, confirming the earlier consensus.
Moreover, since the full complex DVCS amplitudes are imprinted in the angular modulation of the differential cross-section through interference with the Bethe-Heitler process, it is therefore possible to fully reconstruct the DVCS amplitudes from precision measurements with varying charge and spin of the initial lepton beam~\cite{Belitsky:2001ns}.
These advantages have therefore made DVCS an indispensable experimental target for GPD determination.

Experimental data on the DVCS reaction have also accumulated extensively in recent years.
Indeed, the small and intermediate $x_B$ regions have been covered by HERA, HERMES and COMPASS, with the valence region explored at the Jefferson Lab (JLab) in earlier studies~\cite{H1:2007vrx,ZEUS:2008hcd,HERMES:2012gbh,COMPASS:2018pup,CLAS:2018bgk}.
The 12~GeV upgrade at JLab has since substantially extended the kinematic coverage.
While Hall~A collected data for DVCS cross-sections at high $x_B$~\cite{JeffersonLabHallA:2022pnx}, the first CLAS12 beam-spin-asymmetry measurement has been made successfully~\cite{CLAS:2022syx}.
The recent demonstration of neutron DVCS at CLAS then offers extra handles, in addition to the deeply virtual meson (DVMP) production~\cite{Radyushkin:1996ru,Collins:1996fb}, for the quark-flavor separation under the isospin symmetry~\cite{Benali:2020vma,CLAS:2024qhy}.
The future programs at the planned Electron–Ion Collider (EIC) at Brookhaven National Laboratory~\cite{AbdulKhalek:2021gbh} and the proposed Electron–Ion Collider in China (EicC)~\cite{Anderle:2021wcy,Xiao:2026tbs} both include precision DVCS measurements as one of their main experimental goals, hence calling for dedicated high-precision theoretical studies of the  DVCS process.

Recent theoretical advancements in complementary reactions to DVCS have provided the necessary perturbative inputs to access other GPD properties in anticipation of future high-precision experimental data on these currently less-explored reactions.
More specifically, the two-loop CFs have been obtained at LP~\cite{Braun:2024srt} for the flavor-nonsinglet vector channel of double deeply virtual Compton scattering (DDVCS)~\cite{Belitsky:2002tf,Guidal:2002kt}, where the final-state photon is off-shell, thus opening up more kinematic regions compared to DVCS whilst being significantly more challenging experimentally.
For the DVMP processes, the next-to-next-to-leading order (NNLO) CFs have recently become available for longitudinal pion production~\cite{Chen:2026vff} and its crossed-channel counterparts~\cite{Jia:2026ufq}, commonly known as exclusive (light)-meson-induced Drell-Yan processes~\cite{Berger:2001zn}.
The complete theoretical framework for hard-exclusive electroproduction of heavy quarkonium, which is sensitive to the gluon GPDs, has also been established recently~\cite{Guo:2026pfw}.
Furthermore, the single-diffractive hard exclusive processes (SDHEP), which involve three final-state particles~\cite{Qiu:2022bpq,Qiu:2023mrm,Qiu:2024mny}, have also been discussed and their factorization properties have been clarified through a series of studies~\cite{Qiu:2022pla,Nabeebaccus:2023rzr,Nabeebaccus:2024mia}.
These processes provide unique windows to different flavor and spin combinations and offer nontrivial tests of the universality of GPDs.
Nevertheless, DVCS remains the pivotal channel due to its simplicity and experimental accessibility.
For processes that involve additional hadron states, such as DVMP in general, additional nonperturbative inputs are required, e.g., meson DA, thereby increasing the theoretical uncertainties in GPD extractions.
Moreover, the leading-twist contribution of DVMP and its crossed counterpart is induced by the longitudinally polarized photon, hence imposing extra experimental obstacles~\cite{Collins:1996fb}.
The DDVCS reaction with large virtualities, on the other hand, is extremely difficult for precision measurements, as is the SDHEP, which requires hard exclusive measurements of multi-particle final states and is therefore experimentally challenging.

For DVCS, the NNLO CF of the vector nonsinglet was first obtained in Ref.~\cite{Braun:2020yib} by exploiting conformal symmetry in QCD~\cite{Braun:2003rp,Braun:2013tva,Braun:2016qlg}, with the CFs for axialvector nonsinglet~\cite{Braun:2021grd,Gao:2021iqq}, singlet~\cite{Braun:2022bpn}, and the axialvector singlet and transversity channels~\cite{Braun:2021grd,Ji:2023xzk} soon followed.
Together, they provide the complete ingredients for phenomenological predictions of DVCS at ${\cal O}(\alpha_s^2)$.
Previous numerical analysis has shown that the nonsinglet NNLO correction is approximately $10\%$ of the tree-level amplitude for a representative GPD model at $Q^2=4\,\mathrm{GeV}^2$~\cite{Braun:2020yib}, calling for higher-loop calculations to bring the perturbative series under more stringent theoretical control in meeting the future high-precision data at JLab 12~GeV, EIC and EicC.
In parallel, the kinematic higher-power corrections to DVCS have been promoted to twist-six accuracy~\cite{Braun:2020zjm,Braun:2022qly,Braun:2025xlp}, further reducing the theoretical uncertainties over the precision determination of the twist-two GPDs.

In this work, we present the ${\rm N}^3{\rm LO}$ perturbative coefficient function for the flavor-nonsinglet vector channel of the DVCS process.
In combination with our recent complete three-loop GPD evolution kernel~\cite{Chen:2026kvj}, we investigate the phenomenological impact of the ${\rm N^3LO}$ corrections.

\begin{figure}[ht]
 \centering
 \includegraphics[width=\columnwidth]{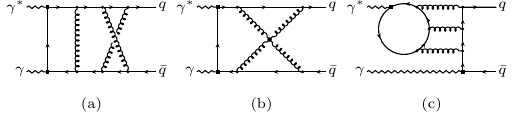}
 \caption{Representative three-loop diagrams for the vector nonsinglet DVCS coefficient.
 (a) Crossed gluon exchange. (b) Four-gluon vertex.
 (c) One photon couples to a closed fermion loop of flavor $f$ while the other to an open fermion line, giving $e_q\sum_f e_f$ after the flavor sum.
Such diagrams first appear at three loops.
Note that the two photons cannot both couple to the fermion loop for the flavor nonsinglet channel. }
 \label{fig:representative-diagrams}
\end{figure}

\emph{Conventions and factorization.}
The DVCS amplitude is the Fourier transform of the nonforward nucleon matrix element of two electromagnetic
currents,
\begin{equation}
    \mathcal A_{\mu\nu}=i\int\mathrm{d}^4y\,e^{-iq\cdot y}
\langle p'|\mathrm T\{j_\mu^{\rm em}(y)j_\nu^{\rm em}(0)\}|p\rangle\, .
\label{eq:Amunu}
\end{equation}
For theoretical studies, it is convenient to adopt the Braun-Manashov-Pirnay (BMP) frame~\cite{Braun:2012hq,Braun:2012bg} where the two lightlike vectors $n,\bar n$, which satisfy $n^2=\bar n^2=0$, are defined as,
\begin{align}
n^\mu=q'^\mu\,, \qquad \bar n^\mu=-q^\mu+(1-\tau)q'^\mu\,,
\end{align}
with $\tau= t/(Q^2+t)$ and $t=\Delta^2=(p'-p)^2$.
$\{n,\bar n\}$ then span the longitudinal plane, allowing us to define the transverse tensors,
$g^\perp_{\mu\nu}=g_{\mu\nu}-(n_\mu\bar n_\nu+
\bar n_\mu n_\nu)/(n\cdot\bar n)$ and
$\epsilon^\perp_{\mu\nu}=\epsilon_{\mu\nu\alpha\beta}
\bar n^\alpha n^\beta/(n\cdot\bar n)$.
These tensors then help us decompose the LP nucleon DVCS amplitude ${\cal A}_{\mu\nu}$ in eq.~\eqref{eq:Amunu} into vector $V$, axialvector $A$, and transversity $T_{\mu\nu}$ channels as,
\begin{equation}
 \mathcal A^{\rm LP}_{\mu\nu}=-g^\perp_{\mu\nu}V
       +\epsilon^\perp_{\mu\nu}A+T_{\mu\nu}\, .
 \label{eq:vector-tensor}
\end{equation}
We are tasked to find the flavor-nonsinglet corrections to the vector channel $V$ at ${\rm N^3LO}$ whose
flavor-nonsinglet (NS) component is directly related to the NS vector Compton form factors (CFFs) ${\cal H}$ and ${\cal E}$,
\begin{equation}
 V_{\rm NS}=\frac{\bar u(p')}{2P^+}
 \left[\gamma^+\mathcal{H}_{\rm NS}
 +\frac{i\sigma^{+\beta}\Delta_\beta}{2m_N}
 \mathcal{E}_{\rm NS}\right]u(p),
 \label{eq:vector-cffs}
\end{equation}
where we have defined $P=(p+p')/2$ and $v^+\equiv n\cdot v$ for an arbitrary $v^\mu$. $\bar u(p')$ and $u(p)$ are the outgoing and incoming nucleon spinors.
Both CFFs ${\cal H}$ and ${\cal E}$ are functions of $t$,
the skewness $\xi=-\Delta^+/(2P^+)$, and $Q^2$.
The LP QCD factorization dictates that the CFFs
can be written as a convolution between a perturbatively calculable CF and the corresponding NS vector GPDs $H_{\rm NS}\,, E_{\rm NS}$,
\begin{align}
    {\cal F}_{\rm NS} (\xi,Q^2,t) = \sum_{q}\int^1_{-1}
\frac{dx}{\xi}\, &C^q_{\rm NS}(z,L,a_s) F^q_{\rm NS}(x,\xi,t,\mu_F)\, ,\label{eq:factorization}
\end{align}
where ${\cal F}_{\rm NS} = {\cal H}_{\rm NS},{\cal E}_{\rm NS}$ for $F=H_{\rm NS},E_{\rm NS}$ and $q$ runs over the active quark flavors.
We note that up to two loops, the nonsinglet CF $C_{\rm NS}^q$ takes the general form $e_q^2 C_{\rm NS}$ with $C_{\rm NS}$ independent of the electric charge.
Starting at the three-loop order, however, terms proportional to $e_q\sum_f e_f$ start to appear in the CF when the photons couple to different quark lines, as in Fig.~\ref{fig:representative-diagrams}(c).
For the special case of having three active quarks $f=u,d,s$, such contributions vanish identically, as $e_q\sum_{f=u,d,s} e_f=0$.
We provide explicit expressions for quarks with arbitrary charges in the Supplemental Material for general phenomenological considerations.
$\mu_F$ is the factorization scale, which we choose to be the same as the renormalization scale $\mu_R$.

The twist-two GPDs are defined as the nonforward matrix element of the renormalized leading-twist nonsinglet vector light-ray operator,
\begin{equation}
 \mathcal O_{\rm NS}^{\rm (V)}(z_1,z_2)= [
 \bar q(z_1n)\slashed n[z_1n,z_2n] q(z_2n)]_R\, ,
 \label{eq:vector-operator}
\end{equation}
with the flavor nonsinglet projection tacitly implied. $[z_1n,z_2n]$ denotes the Wilson line connecting the two quark operators separated along the lightcone, ensuring gauge invariance.
The nonsinglet vector GPDs ${H}_{\rm NS}$ and ${ E}_{\rm NS}$ in the momentum (fraction) space can then be defined accordingly,
\begin{align}
    &P^+\int \frac{\mathrm{d} z}{2\pi} e^{i xz P^+}\bra{p'} \mathcal O_{\rm NS}^{\rm (V)}(-z/2,z/2) \ket{p}\notag\\
    &\quad=\bar u(p')\left[
   \gamma^+ H_{\rm NS}+\frac{i\sigma^{+\nu}\Delta_\nu}{2m_N} E_{\rm NS}\right] u(p)\ ,\label{def:HEq}
\end{align}
where $H_{\rm NS}$ and $E_{\rm NS}$ are functions of $x,\xi,t$ and the reference scale $\mu$, with the scale dependence induced by the twist-two operator renormalization.

Writing $z=(1-x/\xi)/2$, the CF takes the form through three loops,
\begin{align}
 C^q_{\rm NS}(z,L,a_s)&=e_q^2\sum_{\ell=0}^{3}a_s^\ell C_{\rm NS}^{(\ell)}(z,L) \notag\\
 &+a_s^3 e_q\Bigl(\sum_f e_f\Bigr) C_{\rm CS}^{(3)}(z)+O(a_s^4),\,\label{eq:hard}
 \end{align}
 with $a_s=\alpha_s/(4\pi)$ and $L=\ln(\mu_F^2/Q^2)$.
As already discussed, $C_{\rm CS}^{(3)}$ is the new structure first appearing at the three-loop order involving the electric charge summation (CS) over active quark flavors.
The tree-level CF reads
 \begin{align}
 C^{(0)}_{\rm NS}(z)&=\frac1{2z}-\frac1{2(1-z)}.
 \label{eq:tree-level}
\end{align}
The DVCS CFs are real-valued analytic functions for $|x/\xi|< 1$, i.e., in the ERBL region, and can be analytically continued to the $|x/\xi|>1$ (DGLAP) region with $\xi\mapsto\xi-i0$ so that we can perform the $x$-integration in eq.~\eqref{eq:factorization} in the complex plane.

\begin{figure*}[t]
 \centering
 \includegraphics[width=0.87\textwidth]{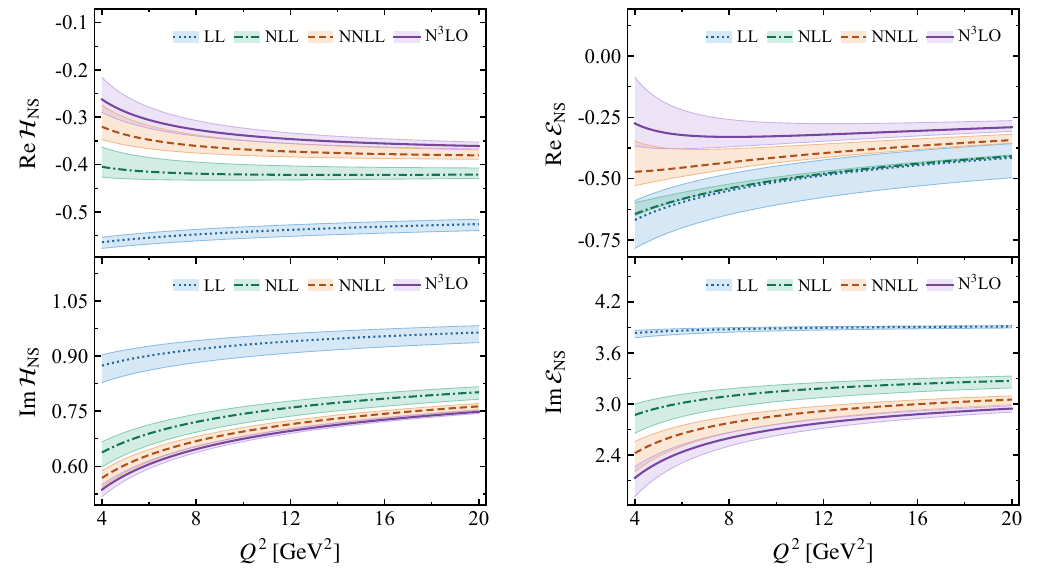}
 \caption{Flavor nonsinglet vector Compton form factors for the GK-inspired input at $\xi=0.1$ and $t=-0.2\,\mathrm{GeV}^2$: real and imaginary parts of $\mathcal{H}_{\rm NS}$ (left) and $\mathcal{E}_{\rm NS}$ (right), shown in the top and bottom rows, respectively.
The highest-order curve (labeled $\mathrm{N^3LO}$) adds the three-loop hard coefficient to the NNLL-evolved input.
Color bands show factorization and renormalization scale variation over $0.75\leq\mu/Q\leq1.25$ with $\mu_R=\mu_F=\mu$.
The uncertainties from model inputs are excluded in the analysis.}
 \label{fig:gk}
\end{figure*}

\begin{figure*}[t]
 \centering
 \includegraphics[width=0.87\textwidth]{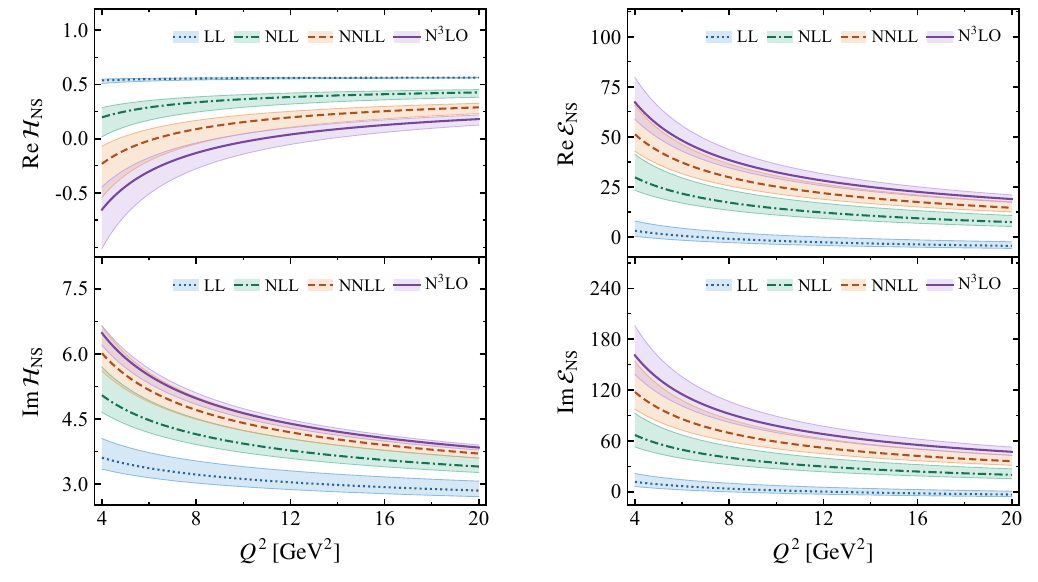}
 \caption{The same kinematics ($\xi=0.1$ and $t=-0.2\,\mathrm{GeV}^2$) and scale variation as in Fig.~\ref{fig:gk}, using the GUMP~1.0 NLO fit. }
 \label{fig:gump}
\end{figure*}

\emph{Three-loop coefficient.}
We first compute the nonsinglet vector CF by matching the partonic $\gamma^*q\to\gamma q$ scattering amplitude onto the corresponding nonsinglet vector quark matrix element to $O(\epsilon^0)$ at the three-loop order.
We employ the machinery for multi-loop calculations, in which the Feynman diagrams are generated by \textsc{FeynArts}~\cite{Hahn:2000kx}.
The flavor-nonsinglet projection eliminates diagrams where neither photon couples to the open quark line. 
Color algebra and charge conjugation then reduce the total number of diagrams to 2158, including 48 that generate the $e_q\sum_f e_f$ term.
We display some of the representative diagrams in Fig.~\ref{fig:representative-diagrams}.
The loop integrals are processed into scalar integrals using our in-house routine.
The scalar integrals are then further reduced into master integrals through the integration-by-parts identities with \textsc{FIRE6}~\cite{Smirnov:2019qkx}, which implements Laporta’s algorithm~\cite{Laporta:1996mq,Laporta:2000dsw}, giving us 407 master integrals after symmetry considerations.
The master integrals are solved using canonical differential equations~\cite{Henn:2013pwa}, with partial assistance from \textsc{Libra}~\cite{Lee:2020zfb}, which helps construct the canonical basis.
The solution to the canonical differential equations takes the form of iterative analytic polylogarithmic integrations and can be computed systematically using \textsc{PolyLogTools}~\cite{Duhr:2019tlz}.
The analytic boundary values are determined by \textsc{AMFlow}~\cite{Liu:2022chg} and the PSLQ algorithm.
In addition, we also calculate the one- and two-loop amplitudes of $\gamma^*q\to\gamma q$ to $O(\epsilon^2)$ and $O(\epsilon)$, respectively, as their contributions enter the three-loop coefficient function through convolution with the renormalization constant of the nonsinglet vector GPDs.
With one- and two-loop GPD evolution kernels in place, together with our recent complete three-loop result~\cite{Chen:2026kvj} built on earlier works~\cite{Braun:2017cih,Ji:2023eni}, we reconstruct the full GPD renormalization constant up to $O(a_s^3)$. We observe exact cancellation between the collinear poles from the UV-renormalized three-loop bare partonic amplitude and the UV poles collected by the renormalization constant of the nonsinglet GPDs. 
This provides a strong mutual check for both the three-loop kernel and the three-loop nonsinglet vector DVCS coefficient function.
The final expression for the three-loop CF entering the flavor nonsinglet vector DVCS channel takes the following schematic form,
\begin{align}
 C^{(3)}_{\rm NS}&=C_F^3C^{(3)}_{3F}+C_F^2 C_A C^{(3)}_{2FA}+C_F C_A^2C^{(3)}_{F2A}\notag\\
 &+C_F^2n_fC^{(3)}_{2Ff}+C_F C_A n_fC^{(3)}_{FAf}+C_F n_f^2C^{(3)}_{F2f}\, ,\notag\\
 C^{(3)}_{\rm CS}&=\frac{(N_c^2-1)(N_c^2-4)}{16N_c^2}\,C_{11}^{(3)}\, ,
 \label{eq:color}
\end{align}
where the color prefactor in $C^{(3)}_{\rm CS}$ comes from $d^{abc}d^{abc}$ with $d^{abc}$ being the totally symmetric tensor of $SU(N_c)$.
All $C^{(3)}_X$ can be written as polynomials in $L$ of at most degree three, and the polynomial coefficients are expressible as combinations of rational prefactors,  Riemann zeta values $\zeta_n$, and harmonic polylogarithms~\cite{Remiddi:1999ew} carrying indices of only $0$ and $1$ with maximum transcendental weight six.
The explicit expressions for the nonsinglet vector coefficient function through three loops are given in the Supplemental Material.

\emph{Impact on Compton form factors.}
We illustrate the three-loop effect using two distinct GPD models: the GK model~\cite{Kroll:2012sm} and the GPDs-through-universal-moment-parameterization (GUMP)~\cite{Guo:2023ahv,Guo:2025muf}, with the latter constructed via a global analysis of experimental and lattice inputs that determine the conformal moments in the Gegenbauer expansion of GPDs.
We employ the parameters from the GUMP~1.0 NLO fit for all of our numerical analysis.
The model parameters are taken at the reference scale of $\mu_0=2~{\rm GeV}$ with three active quarks, i.e., $n_f=3$.
However, for the flavor-nonsinglet combination, only the $u$ and $d$ quark GPDs are involved since the strange quark is an isospin singlet.
These models allow us to quantify the effects of the newly computed three-loop hard function on the CFFs.

The leading-logarithmic (LL), next-to-leading-log\-arithmic (NLL), and NNLL predictions for the nonsinglet vector CFFs are made by combining the hard CFs through tree level, one loop, and two loops with one-, two-, and three-loop GPD evolution, respectively.
In each figure, the $\mathrm{N^3LO}$ curve is obtained by convoluting the hard CF $C^{q}_{\rm NS}$ through three loops with the three-loop-evolved GPD, thus isolating the correction induced by the three-loop CF. 
The central curve corresponds to $\mu=Q$, and the color bands are generated from varying the common scale $\mu_F=\mu_R$ over nine equally spaced values from $0.75Q$ to $1.25Q$.
Throughout our phenomenological analysis, we employ $n_f=3$ with the same five-loop $\alpha_s$-running~\cite{Baikov:2016tgj} ($\alpha_s(2\,\mathrm{GeV})=0.305$) to highlight the effects of higher-order corrections from CFs and GPD evolution.

For the GK model, Fig.~\ref{fig:gk} demonstrates that the ${\rm N^3LO}$ correction is still sizable compared to its lower-order counterparts, especially at moderate $Q^2$ region where experimental data are more abundant, even though the differences between ${\rm N^3LO}$ and ${\rm NNLL}$ are generically smaller than those between ${\rm NNLL}$ and ${\rm NLL}$, implying reasonable perturbative convergence.
At $\mathrm{N^3LO}$, $\operatorname{Re}\mathcal{E}_{\rm NS}$ decreases up to $Q^2\simeq8\,\mathrm{GeV}^2$ before increasing again, whereas the lower-order curves increase throughout hence constituting a new feature at the three-loop order.
We note that the seemingly small corrections from LL to NLL in ${\rm Re}\,{\cal E}_{\rm NS}$ shown in the upper right panel of Fig.~\ref{fig:gk} also persist even at $Q=\mu=\mu_0$, where there is no evolution, implying that it is a unique feature of the GK model.
For the GK model, each successive higher order increases the real parts and decreases the imaginary parts of the CFFs at $\mu=Q$.
More quantitatively, as $Q^2$ increases from $4$ to $20\,\mathrm{GeV}^2$ with $\mu=Q$, the relative difference between the complex CFFs at NNLL and ${\rm N^3LO}$, which we define as $|\mathcal{F}_{\mathrm{N^3LO}}-\mathcal{F}_{\rm NNLL}|/|\mathcal{F}_{\rm NNLL}|$,
falls from $10.09\%$ to $2.88\%$ for $\mathcal{H}_{\rm NS}$ and from $14.23\%$ to $3.84\%$ for $\mathcal{E}_{\rm NS}$.
It is unsurprising, from the power and strong expansion point of view, that the perturbative results are under more theoretical control in the large-$Q^2$ region, as can be well observed in Fig.~\ref{fig:gk}, although for each CFF component, the size of scale uncertainties can be quite different at a given $Q^2$.

The GUMP model offers a relatively different picture for $\mathcal{E}_{\rm NS}$ (Fig.~\ref{fig:gump}) and ${\rm Re}\,{\cal H}_{\rm NS}$ where the perturbative convergence is quantitatively slower even at $Q^2=20~{\rm GeV}^2$.
At $\mu=Q$, the relative change from NNLL to $\mathrm{N^3LO}$ following the definition above is $10.45\%$ for $\mathcal{H}_{\rm NS}$ and $35.99\%$ for $\mathcal{E}_{\rm NS}$ at $Q^2=4\,\mathrm{GeV}^2$.
At $Q^2=20\,\mathrm{GeV}^2$, the corresponding changes are $4.75\%$ and $30.60\%$, respectively.
For $\mathcal{E}_{\rm NS}$, the $\xi^2$ and $\xi^4$ partial-wave contributions at $\xi=0.1,\, t=-0.2\,\mathrm{GeV}^2$ nearly cancel at LO but yield a sizable total contribution at NLO already at $Q=\mu=\mu_0$, without GPD evolution.
In comparison, the imaginary part of $\mathcal{H}_{\rm NS}$ shows tighter control over the plotted $Q^2$ range.

The qualitatively different behaviors of the two models under higher-loop corrections are encouraging for precision phenomenology studies and, ultimately, the experimental extraction of GPDs, as they allow us to determine the GPD parameterization more definitively once more precision data from JLab 12~GeV, EIC, and EicC become available. The sensitivity of the CFFs to higher-$\alpha_s$ corrections also validates our endeavor to pursue precision calculations in QCD. In addition, we note that the large values of ${\rm Re}\,{\cal E}_{\rm NS}$ and ${\rm Im}\,{\cal E}_{\rm NS}$ produced by the current GUMP model make it highly distinguishable from the GK model, and through continuous global fitting improvements using updated experimental measurements and extended conformal moment expansion, the GUMP model can systematically enhance our understanding of GPDs. 

\emph{Conclusions.}
We have, for the first time, calculated the analytic three-loop vector flavor-nonsinglet DVCS coefficient function, which is the necessary ingredient and the first step towards advancing the DVCS cross-section predictions to the $O(\alpha_s^3)$, in anticipation of the precision era of hadron physics.
Numerical analysis over two distinct GPD models shows that the three-loop effects can become sizable at current and future experimental kinematic domains and can lead to qualitatively different behaviors over $Q^2$. Our results provide an unprecedented glimpse into the nontrivial features of DVCS observables at the ${\rm N^3LO}$, which may persist in other channels, or in other exclusive processes in general, hence calling for more precision QCD calculations. 
Together with improvements over power corrections and the undetermined ${\rm N^3LO}$ axialvector and singlet contributions, we shall achieve much better perturbative control over the DVCS observables, thereby enhancing the precision extraction of GPDs by confronting theoretical predictions with future high-quality data from JLab, EIC, and EicC.

\paragraph{Acknowledgments.}
We thank Yu-Ming Wang for illuminating discussions.
L.B.C.\ acknowledges support from the National Natural Science Foundation of China under Grant No.\ 12622504, by the Guangdong Basic and Applied Basic Research Foundation under grant No. 2025B1515020009.
Y.J. is grateful for the support from the National Natural Science Foundation of China under Grant No.12535006 and No.12647103, from the Guangdong Basic and Applied Basic Research Foundation under Grant No. 2026A1515011306, and from the University Development Fund of the Chinese University of Hong Kong, Shenzhen, under the Grant No. UDF01003869.
B.X.S.\ acknowledges support from the National Natural Science Foundation of China under Grant Nos.~12325503 and 12647170.
We acknowledge the use of generative AI tools for writing code to compute various convolution integrals.
The three-loop bare amplitudes, however, were calculated by us one year ago without LLM assistance.
We take responsibility for all results presented in this article.

\renewcommand{\bibfont}{\footnotesize}
\bibliographystyle{apsrev4-1}
\bibliography{references}

\onecolumngrid
\clearpage

\setcounter{equation}{0}
\renewcommand{\theequation}{S\arabic{equation}}
\renewcommand{\theHequation}{supp.\arabic{equation}}
\allowdisplaybreaks

\section*{Supplemental Material}
We give the hard coefficients in Eqs.~\eqref{eq:hard} and \eqref{eq:color}
in the $\overline{\mathrm{MS}}$ scheme with $T_F=1/2$ and $\mu_F=\mu_R=\mu$.
We define $z=(1-x/\xi)/2$ and $\bar z=1-z$.
The $x$-convolution integral in the factorization formula~\eqref{eq:factorization} can be evaluated in the complex plane with $\xi\to\xi-i0$.
For harmonic polylogarithms~\cite{Remiddi:1999ew} we use $H_w=H_w(z)$ and
$H_{2,w}=H_{0,1,w}\, , H_{3,w}=H_{0,0,1,w}, \cdots$.

\subsection*{Tree-level and one-loop coefficients}
With $L=\ln(\mu^2/Q^2)$, we obtain
\begin{align}
 C_{\rm NS}^{(0)}(z)&=\frac{1}{2z}-\frac{1}{2\bar z} = \frac{1}{2z\bar z}\bigg\{[\bar z]-[z\to\bar z]\bigg\},\notag\\
 C_{\rm NS}^{(1)}(z,L)&=\frac{C_F}{2z\bar z}\bigg\{\left[\bar z\left[\ln^2 z-9-(3+2\ln z)L\right]-3z\ln z\right]-[z\to\bar z]\bigg\}\, ,
 \label{eq:sm-low}
\end{align}
where the replacement $z\to\bar z$ clearly implies $\bar z = 1-z\to z$.
\subsection*{Two-loop coefficient}
\begin{equation}
 C_{\rm NS}^{(2)}(z,L)=\sum_{j=0}^{2} \frac{L^j}{2z\bar z}\bigg\{\bigl[
 C_F^2 {\bm C}_{\mathrm{FF},j}+C_F C_A {\bm C}_{\mathrm{FA},j}+C_F n_f {\bm C}_{\mathrm{Ff},j}\bigr](z) - [z\to\bar z]\bigg\}.
 \label{eq:sm-two}
\end{equation}
\small
\setlength{\jot}{1pt} 
The three functions in the constant part of the $L$ expansion read,
\begin{align}
{\bm C}_{\mathrm{FF},0}(z)={}& -\frac{z}{8}\bigl(331 +128\zeta_2 -136\zeta_3 +196\zeta_4\bigr) +\frac{1}{2}\Bigl[12\zeta_2 +8\zeta_3 +z\bigl(121 -88\zeta_2 +16\zeta_3\bigr) -96z^2 +144z^2\zeta_2 -96z^3\zeta_2\Bigr]\,\ln z \notag \\*
&{} -\frac{1}{2}\bigl(18 -25z +4z\zeta_2\bigr)\,\ln^2 z -2\bigl(7 -3\zeta_2 -26z +5z\zeta_2 +24z^2\bigr)\,H_{2} -\frac{z}{3}\,\ln^3 z +24z\bigl(2 -3z +2z^2\bigr)\,H_{3} \notag \\
&{} -6z\bigl(7 -12z +8z^2\bigr)\,H_{2,0} +4\bigl(1 -3z\bigr)\,H_{2,1} +\frac{\bar z}{2}\,\bigl(\ln^4 z +16H_{2,0,0}\bigr) -2\bigl(8 -9z\bigr)\,H_{4} +4\bigl(2 -3z\bigr)\,H_{3,0} \notag \\*
&{} +2\bigl(4 -5z\bigr)\,H_{3,1} -2\bigl(6 -11z\bigr)\,H_{2,2} +2\bigl(3 -5z\bigr)\,H_{2,1,0} +2z\,H_{2,1,1}\,,\notag\\
{\bm C}_{\mathrm{FA},0}(z)={}& z\biggl(\frac{5465}{72} +6\zeta_2 -24\zeta_3 +\frac{15}{2}\zeta_4\biggr) -\frac{1}{54}\Bigl[610 -756\zeta_3 +z\bigl(779 -1188\zeta_2 +1080\zeta_3\bigr) -1296z^2 +1944z^2\zeta_2 \notag \\*
&{} -1296z^3\zeta_2\Bigr]\,\ln z +\frac{1}{18}\bigl(134 -36\zeta_2 -191z +54z\zeta_2\bigr)\,\ln^2 z +\frac{2}{9}\bigl(51 -18\zeta_2 -76z +27z\zeta_2 +108z^2\bigr)\,H_{2} \notag \\
&{} -\frac{\bar z}{9}\,\bigl(11\ln^3 z +54H_{2,0,0}\bigr) -\frac{z}{3}\bigl(77 -108z +72z^2\bigr)\,H_{3} +2z\bigl(11 -18z +12z^2\bigr)\,H_{2,0} +\frac{22z}{3}\,H_{2,1} +2\bigl(4 -5z\bigr)\,H_{4} \notag \\*
&{} -2\bigl(2 -3z\bigr)\,\bigl(H_{3,0} +H_{3,1} +H_{2,1,0}\bigr) +2\bigl(3 -5z\bigr)\,H_{2,2}\,,\notag\\
{\bm C}_{\mathrm{Ff},0}(z)={}& -\frac{457z}{36} +\frac{1}{27}\bigl(38 +31z\bigr)\,\ln z -\frac{1}{9}\bigl(10 -7z\bigr)\,\ln^2 z -\frac{4}{9}\bigl(3 +4z\bigr)\,H_{2} +\frac{2\bar z}{9}\,\ln^3 z +\frac{2z}{3}\,\bigl(H_{3} -2H_{2,1}\bigr)\,.\label{eq:supp-FF0}
\\
\intertext{The coefficients of $L$ and $L^2$ are}
{\bm C}_{\mathrm{FF},1}(z)={}& -\frac{z}{2}\bigl(51 -4\zeta_2 -48\zeta_3\bigr) +\bigl(18 -7z\bigr)\,\ln z -\bigl(3 -4z\bigr)\,\ln^2 z -8z\,H_{2} -2\bar z\,\bigl(\ln^3 z +4H_{2,0}\bigr) +4\bigl(2 -z\bigr)\,H_{3}\,,\notag\\
{\bm C}_{\mathrm{FA},1}(z)={}& \frac{z}{6}\bigl(215 -72\zeta_3\bigr) -\frac{1}{9}\bigl(134 -36\zeta_2 -137z +36z\zeta_2\bigr)\,\ln z +\frac{\bar z}{3}\,\bigl(11\ln^2 z -12H_{3} +12H_{2,0}\bigr) +\frac{22z}{3}\,H_{2}\,,\notag\\
{\bm C}_{\mathrm{Ff},1}(z)={}& -\frac{19z}{3} +\frac{2}{9}\bigl(10 -7z\bigr)\,\ln z -\frac{2\bar z}{3}\,\ln^2 z -\frac{4z}{3}\,H_{2}\,,\notag\\
{\bm C}_{\mathrm{FF},2}(z)={}& -\frac{1}{2}\Bigl[z\bigl(9-4\zeta_2\bigr)-4\bigl(3-2z\bigr)\,\ln z-4\bar z\,\ln^2 z+4z\,H_{2}\Bigr]\,,\notag\\
{\bm C}_{\mathrm{FA},2}(z)={}& \frac{11}{6}\bigl(3z-2\bar z\,\ln z\bigr)\,,\notag\\
{\bm C}_{\mathrm{Ff},2}(z)={}& -\frac{1}{3}\bigl(3z-2\bar z\,\ln z\bigr)\,.\label{eq:supp-FF1}
\end{align}

\subsection*{Three-loop coefficient}
\begin{align}
 C_{\rm NS}^{(3)}(z,L)=\sum_{j=0}^{3} \frac{L^j}{2z\bar z}\,\bigg\{\bigg[
 &C_F^3 {\bm C}_{\mathrm{3F},j}+C_F^2 C_A {\bm C}_{\mathrm{2FA},j}+C_F C_A^2 {\bm C}_{\mathrm{F2A},j}\notag\\
 &{}+C_F^2 n_f {\bm C}_{\mathrm{2Ff},j}+C_F C_A n_f {\bm C}_{\mathrm{FAf},j}+C_F n_f^2 {\bm C}_{\mathrm{F2f},j}\bigg](z)-[z\to\bar z]\bigg\}.
 \label{eq:sm-three}
\end{align}
First, we present the explicit expressions of ${\bm C}_{X,0}$,
\begin{align}
{\bm C}_{\mathrm{3F},0}(z)={}& z\biggl(\frac{7255}{24} +\frac{899}{6}\zeta_2 +\frac{1534}{3}\zeta_3 -\frac{4315}{12}\zeta_4 +\frac{3901}{3}\zeta_5 -1862\zeta_2\zeta_3 +274\zeta_3^2 +\frac{26041}{36}\zeta_6\biggr) +4z^2\bigl(3-2z\bigr)\bigl(148\zeta_4 \notag \\*
&{} -10\zeta_5 +233\zeta_2\zeta_3\bigr) +\frac{1}{3z}\bigl(180\zeta_3 +401\zeta_4 +960\zeta_5 +104\zeta_2\zeta_3\bigr) -\frac{20}{3z^2}\bigl(6\zeta_4 +10\zeta_5 +\zeta_2\zeta_3\bigr) \notag \\
&{} -\biggl[59\zeta_2 -\frac{424}{3}\zeta_3 +\frac{5}{3}\zeta_4 -28\zeta_5 -68\zeta_2\zeta_3 +z\biggl(\frac{14075}{24} -162\zeta_2 +\frac{2081}{3}\zeta_3 -\frac{5365}{3}\zeta_4 +708\zeta_5 +188\zeta_2\zeta_3\biggr) -4z^2\bigl(138 \notag \\
&{} +153\zeta_2 +328\zeta_3 -1548\zeta_4\bigr) +8z^3\bigl(91\zeta_2 +48\zeta_3 -616\zeta_4\bigr) +\frac{40\zeta_3}{z} -\frac{2}{3\bar z}\bigl(10\zeta_2 +106\zeta_3 +7\zeta_4\bigr) +\frac{20\zeta_3}{\bar z^2}\biggr]\,\ln z \notag \\
&{} +\biggl[\frac{1073}{24} +\frac{104}{3}\zeta_2 -81\zeta_3 -\frac{11}{2}\zeta_4 +z\biggl(\frac{2947}{24} +21\zeta_2 -143\zeta_3 +\frac{271}{2}\zeta_4\biggr) -4z^2\bigl(57 +57\zeta_2 -223\zeta_3\bigr) +288z^3\zeta_2 \notag \\
&{} -728z^3\zeta_3 -\frac{10}{3\bar z} -\frac{12\zeta_2}{\bar z} +\frac{10\zeta_2}{3\bar z^2}\biggr]\,\ln^2 z +\frac{1}{3}\biggl[526 +582\zeta_2 +602\zeta_3 +377\zeta_4 -z\bigl(2690 +1407\zeta_2 +11788\zeta_3 \notag \\
&{} -51\zeta_4\bigr) +12z^2\bigl(220 +112\zeta_2 +2029\zeta_3\bigr) -14232z^3\zeta_3 +\frac{20\zeta_2}{z} +\frac{24\zeta_3}{z} -\frac{20\zeta_2}{\bar z} +\frac{496\zeta_3}{\bar z} -\frac{100\zeta_3}{\bar z^2}\biggr]\,H_{2} \notag \\
&{} +\frac{1}{9}\biggl[56\zeta_2 +84\zeta_3 +z\bigl(25 -126\zeta_2 -144\zeta_3\bigr) -144z^2 +216z^2\zeta_2 -144z^3\zeta_2 -\frac{2\zeta_2}{\bar z}\biggr]\,\ln^3 z -\frac{1}{3}\biggl[201 +442\zeta_2 \notag \\
&{} -928\zeta_3 +2z\bigl(467 +160\zeta_2 +888\zeta_3\bigr) +1452z^2 -1152z^2\zeta_2 -2184z^3 +768z^3\zeta_2 +\frac{20}{\bar z} -\frac{96\zeta_2}{\bar z} +\frac{20\zeta_2}{\bar z^2}\biggr]\,H_{3} \notag \\
&{} -\frac{1}{3}\biggl[134 +4\zeta_2 -248\zeta_3 -z\bigl(2069 +564\zeta_2 -400\zeta_3\bigr) -84z^2 +288z^2\zeta_2 +2184z^3 -192z^3\zeta_2 -\frac{20}{\bar z} +\frac{4\zeta_2}{\bar z}\biggr]\,H_{2,0} \notag \\
&{} +\frac{1}{3}\biggl[229 -410\zeta_2 +296\zeta_3 -2z\bigl(743 -1284\zeta_2 +596\zeta_3\bigr) +1656z^2 -4236z^2\zeta_2 +2424z^3\zeta_2 -\frac{20}{z}\biggr]\,H_{2,1} \notag \\
&{} -\frac{1}{36}\bigl(162 -187z +36z\zeta_2\bigr)\,\ln^4 z +\frac{1}{3}\bigl(489 +540\zeta_2 -561z -500z\zeta_2 +1944z^2 -2112z^3\bigr)\,H_{4} \notag \\
&{} -\frac{2}{3}\biggl(149 +148\zeta_2 -1219z -128z\zeta_2 +1212z^2 -192z^3 +\frac{36}{\bar z} -\frac{10}{\bar z^2}\biggr)\,H_{3,0} +\frac{2}{3}\biggl(88 -202\zeta_2 -253z +258z\zeta_2 -708z^2 \notag \\
&{} +864z^3 -\frac{2}{\bar z}\biggr)\,H_{3,1} -\frac{2}{3}\biggl(101 +96\zeta_2 +668z -56z\zeta_2 -96z^2 -864z^3 -\frac{36}{\bar z} +\frac{10}{\bar z^2}\biggr)\,H_{2,0,0} -\frac{2}{3}\biggl(143 -110\zeta_2 -534z \notag \\
&{} +242z\zeta_2 +384z^2 +192z^3 -\frac{10}{\bar z}\biggr)\,H_{2,2} +\frac{1}{3}\biggl(206 -64\zeta_2 -1565z +264z\zeta_2 +2760z^2 -1344z^3 +\frac{20}{z} +\frac{4}{\bar z}\biggr)\,H_{2,1,0} \notag \\
&{} +\frac{2}{3}\bigl(37 +42\zeta_2 -58z -42z\zeta_2 -144z^2\bigr)\,H_{2,1,1} +\frac{z}{10}\,\ln^5 z -2\bigl(32 +5z\bigr)\,H_{5} -\frac{2}{3}\bigl(30 -361z +1302z^2 \notag \\
&{} -1068z^3\bigr)\,H_{4,0} -\frac{2}{3}\bigl(101 +906z -2016z^2 +1344z^3\bigr)\,H_{4,1} +\frac{4}{3}\biggl(49 -149z +543z^2 -462z^3 -\frac{1}{\bar z}\biggr)\,H_{3,0,0} \notag \\
&{} +\frac{2}{3}\biggl(163 +331z -792z^2 +528z^3 -\frac{50}{\bar z} +\frac{10}{\bar z^2}\biggr)\,H_{3,2} +\frac{2}{3}\biggl(49 +322z -792z^2 +528z^3 -\frac{2}{\bar z}\biggr)\,H_{3,1,0} \notag \\
&{} +6\bigl(7 +13z -24z^2 +16z^3\bigr)\,H_{3,1,1} +\frac{4}{3}\biggl(20 -42z +108z^2 -72z^3 +\frac{1}{\bar z}\biggr)\,H_{2,0,0,0} +\frac{2}{3}\biggl(21 -355z +360z^2 -240z^3 \notag \\
&{} +\frac{50}{\bar z} -\frac{10}{\bar z^2}\biggr)\,H_{2,3} +\frac{2}{3}\bigl(46 -307z +792z^2 -528z^3\bigr)\,H_{2,2,0} -\frac{4}{3}\biggl(100 -430z +627z^2 -318z^3 +\frac{1}{z}\biggr)\,H_{2,2,1} \notag \\
&{} -\frac{2}{3}\biggl(133 -881z +1584z^2 -1056z^3 -\frac{2}{\bar z}\biggr)\,H_{2,1,0,0} +\frac{2}{3}\biggl(85 -991z +1902z^2 -1068z^3 +\frac{2}{z}\biggr)\,H_{2,1,2} \notag \\
&{} +\frac{2}{3}\bigl(4 +173z -432z^2 +288z^3\bigr)\,H_{2,1,1,0} +\frac{4}{3}\bigl(8 -43z\bigr)\,H_{2,1,1,1} +\frac{\bar z}{6}\,\ln^6 z -4\bigl(48 -55z\bigr)\,H_{6} +\frac{16}{3}\bigl(13 -7z\bigr)\,H_{5,0} \notag \\
&{} +\frac{16}{3}\bigl(123 -131z\bigr)\,H_{5,1} +8\bigl(2 -7z\bigr)\,H_{4,0,0} -\frac{8}{3}\bigl(103 -93z\bigr)\,H_{4,2} -\frac{4}{3}\bigl(181 -217z\bigr)\,H_{4,1,0} -\frac{16}{3}\bigl(63 -61z\bigr)\,H_{4,1,1} \notag \\
&{} +8\bigl(3 -4z\bigr)\,H_{3,0,0,0} +\frac{8}{3}\bigl(16 -15z\bigr)\,H_{3,3} -\frac{8}{3}\bigl(5 +8z\bigr)\,H_{3,2,0} +\frac{8}{3}\bigl(127 -121z\bigr)\,H_{3,2,1} -\frac{4}{3}\bigl(131 -181z\bigr)\,H_{3,1,0,0} \notag \\
&{} +\frac{8}{3}\bigl(38 -61z\bigr)\,H_{3,1,2} -\frac{4}{3}\bigl(163 -173z\bigr)\,H_{3,1,1,0} +\frac{4}{3}\bigl(36 -49z\bigr)\,H_{3,1,1,1} +\frac{112\bar z}{3}\,H_{2,0,0,0,0} +\frac{8}{3}\bigl(13 -3z\bigr)\,H_{2,4} \notag \\
&{} +\frac{8}{3}\bigl(1 -11z\bigr)\,H_{2,3,0} +4\bigl(40 -57z\bigr)\,H_{2,3,1} -\frac{32}{3}\bigl(7 -4z\bigr)\,H_{2,2,0,0} -\frac{4}{3}\bigl(64 -109z\bigr)\,H_{2,2,2} -\frac{4}{3}\bigl(1 +23z\bigr)\,H_{2,2,1,0} \notag \\
&{} -8\bigl(17 -14z\bigr)\,H_{2,2,1,1} -4\bigl(5 -11z\bigr)\,H_{2,1,0,0,0} +\frac{4}{3}\bigl(68 -87z\bigr)\,H_{2,1,3} +\frac{4}{3}\bigl(77 -125z\bigr)\,H_{2,1,2,0} -\frac{112}{3}\bigl(2 \notag \\*
&{} -3z\bigr)\,H_{2,1,2,1} -\frac{44}{3}\bigl(15 -19z\bigr)\,H_{2,1,1,0,0} -\frac{8}{3}\bigl(4 -7z\bigr)\,H_{2,1,1,2} +\frac{4}{3}\bigl(103 -113z\bigr)\,H_{2,1,1,1,0} +24z\,H_{2,1,1,1,1}\,.\label{eq:supp-3F0}
\end{align}

\begin{align}
{\bm C}_{\mathrm{2FA},0}(z)={}& -\biggl[z\biggl(\frac{9161}{12} +\frac{15217}{54}\zeta_2 -\frac{7660}{9}\zeta_3 -\frac{18071}{12}\zeta_4 +2691\zeta_5 -\frac{16028}{9}\zeta_2\zeta_3 +\frac{950}{3}\zeta_3^2 +\frac{2893}{18}\zeta_6\biggr) +\frac{z^2}{3}\bigl(3-2z\bigr)\bigl(3893\zeta_4 \notag \\*
&{} -540\zeta_5 +2856\zeta_2\zeta_3\bigr) +\frac{1}{6z}\bigl(1204\zeta_3 +2511\zeta_4 +2200\zeta_5 +236\zeta_2\zeta_3\bigr) -\frac{2}{z^2}\bigl(128\zeta_4 +30\zeta_5 +3\zeta_2\zeta_3\bigr)\biggr] +\biggl[\frac{283}{3} +\frac{349}{3}\zeta_2 \notag \\
&{} +\frac{166}{9}\zeta_3 -238\zeta_4 +40\zeta_5 -44\zeta_2\zeta_3 +z\biggl(\frac{1017079}{648} -\frac{2359}{3}\zeta_2 +\frac{581}{9}\zeta_3 -\frac{4789}{6}\zeta_4 +500\zeta_5 +160\zeta_2\zeta_3\biggr) -z^2\biggl(1956 \notag \\
&{} -\frac{2234}{3}\zeta_2 -304\zeta_3 -6156\zeta_4\biggr) -z^3\biggl(\frac{596}{3}\zeta_2 +864\zeta_3 +5448\zeta_4\biggr) +\frac{36\zeta_3}{z} -\frac{2}{3\bar z}\bigl(64\zeta_2 +319\zeta_3 +7\zeta_4\bigr) +\frac{128\zeta_3}{\bar z^2}\biggr]\,\ln z \notag \\
&{} -\biggl[\frac{11825}{72} +\frac{385}{9}\zeta_2 -\frac{107}{3}\zeta_3 -\frac{1}{2}\zeta_4 +z\biggl(\frac{40621}{216} -66\zeta_2 -110\zeta_3 +\frac{187}{2}\zeta_4\biggr) -z^2\biggl(\frac{1538}{3} -69\zeta_2 -1044\zeta_3\biggr) +\frac{310}{3}z^3\zeta_2 \notag \\
&{} -920z^3\zeta_3 -\frac{64}{3\bar z} -\frac{107\zeta_2}{3\bar z} +\frac{64\zeta_2}{3\bar z^2}\biggr]\,\ln^2 z -\biggl[\frac{30124}{81} +\frac{1463}{9}\zeta_2 +\frac{4862}{9}\zeta_3 -23\zeta_4 -z\biggl(\frac{154558}{81} +\frac{6329}{27}\zeta_2 +\frac{49688}{9}\zeta_3 \notag \\
&{} -\frac{472}{3}\zeta_4\biggr) +\frac{80z^2}{3}\bigl(83 +18\zeta_2 +369\zeta_3\bigr) -5440z^3\zeta_3 +\frac{6\zeta_2}{z} +\frac{8\zeta_3}{z} -\frac{6\zeta_2}{\bar z} +\frac{566\zeta_3}{3\bar z} -\frac{30\zeta_3}{\bar z^2}\biggr]\,H_{2} -\frac{1}{27}\biggl[8 +6\zeta_2 \notag \\
&{} -378\zeta_3 -z\bigl(475 +210\zeta_2 -144\zeta_3\bigr) -216z^2 +324z^2\zeta_2 -216z^3\zeta_2 -\frac{6\zeta_2}{\bar z}\biggr]\,\ln^3 z +\biggl[\frac{20873}{81} +\frac{298}{3}\zeta_2 -\frac{1012}{3}\zeta_3 \notag \\
&{} +z\biggl(591 +\frac{2156}{9}\zeta_2 +\frac{1708}{3}\zeta_3\biggr) -\frac{1370z^2}{3} -576z^2\zeta_2 +\frac{596z^3}{3} +384z^3\zeta_2 +\frac{6}{\bar z} -\frac{110\zeta_2}{3\bar z} +\frac{6\zeta_2}{\bar z^2}\biggr]\,H_{3} +\biggl[\frac{281}{27} \notag \\
&{} +\frac{466}{9}\zeta_2 -\frac{208}{3}\zeta_3 -z\biggl(\frac{11272}{9} +\frac{3016}{9}\zeta_2 -\frac{548}{3}\zeta_3\biggr) +1482z^2 +144z^2\zeta_2 -\frac{596z^3}{3} -96z^3\zeta_2 -\frac{128}{3\bar z} +\frac{4\zeta_2}{3\bar z}\biggr]\,H_{2,0} \notag \\
&{} -\biggl[\frac{3475}{27} -\frac{1436}{9}\zeta_2 +\frac{100}{3}\zeta_3 -z\biggl(\frac{76114}{81} -\frac{9226}{9}\zeta_2 +352\zeta_3\biggr) +\frac{3220z^2}{3} -1536z^2\zeta_2 +800z^3\zeta_2 -\frac{128}{3z}\biggr]\,H_{2,1} \notag \\
&{} +\frac{1}{18}\bigl(134 -36\zeta_2 -179z +45z\zeta_2\bigr)\,\ln^4 z -\biggl(\frac{9527}{27} +\frac{632}{3}\zeta_2 +\frac{4705z}{27} -\frac{656}{3}z\zeta_2 -570z^2 +\frac{244z^3}{3}\biggr)\,H_{4} \notag \\
&{} +\biggl(\frac{4120}{27} +\frac{184}{3}\zeta_2 -\frac{19639z}{27} -\frac{212}{3}z\zeta_2 +272z^2 +288z^3 +\frac{214}{3\bar z} -\frac{128}{3\bar z^2}\biggr)\,H_{3,0} +\biggl(\frac{238}{27} +\frac{68}{3}\zeta_2 +\frac{508z}{3} -\frac{148}{3}z\zeta_2 \notag \\
&{} +38z^2 -\frac{620z^3}{3} +\frac{4}{3\bar z}\biggr)\,H_{3,1} +\biggl(\frac{1730}{9} +\frac{104}{3}\zeta_2 +\frac{5794z}{9} -24z\zeta_2 -794z^2 -\frac{620z^3}{3} -\frac{214}{3\bar z} +\frac{128}{3\bar z^2}\biggr)\,H_{2,0,0} \notag \\
&{} +\biggl(\frac{1199}{27} -\frac{172}{3}\zeta_2 -\frac{8416z}{27} +100z\zeta_2 +912z^2 -288z^3 -\frac{6}{\bar z}\biggr)\,H_{2,2} -\biggl(\frac{853}{27} -\frac{32}{3}\zeta_2 -\frac{9851z}{27} +\frac{224}{3}z\zeta_2 +1046z^2 \notag \\
&{} -\frac{1484z^3}{3} +\frac{6}{z} +\frac{4}{3\bar z}\biggr)\,H_{2,1,0} -\frac{2}{3}\bigl(19 +56\zeta_2 -133z -52z\zeta_2 -72z^2\bigr)\,H_{2,1,1} -\frac{11\bar z}{9}\,\ln^5 z +\frac{2}{9}\bigl(1376 -1309z\bigr)\,H_{5} \notag \\
&{} -\frac{4}{9}\bigl(98 -11z -1782z^2 +1692z^3\bigr)\,H_{4,0} -\biggl(\frac{346}{9} -\frac{6010z}{9} +1152z^2 -768z^3\biggr)\,H_{4,1} -\biggl(\frac{1336}{9} -\frac{1918z}{9} \notag \\
&{} +720z^2 -704z^3 -\frac{4}{3\bar z}\biggr)\,H_{3,0,0} -\biggl(\frac{64}{9} +\frac{3980z}{9} -648z^2 +432z^3 -\frac{38}{\bar z} +\frac{6}{\bar z^2}\biggr)\,H_{3,2} -\frac{2}{9}\biggl(391 +405z -1620z^2 \notag \\
&{} +1080z^3 -\frac{6}{\bar z}\biggr)\,H_{3,1,0} -\frac{2}{9}\bigl(76 +399z -324z^2 +216z^3\bigr)\,H_{3,1,1} -\frac{4}{9}\biggl(217 -184z +162z^2 -108z^3 +\frac{3}{\bar z}\biggr)\,H_{2,0,0,0} \notag \\
&{} +\frac{2}{9}\biggl(122 +1002z -972z^2 +648z^3 -\frac{171}{\bar z} +\frac{27}{\bar z^2}\biggr)\,H_{2,3} -\biggl(\frac{74}{3} -\frac{1804z}{9} +648z^2 -432z^3\biggr)\,H_{2,2,0} +\biggl(\frac{430}{3} \notag \\
&{} -\frac{6656z}{9} +1248z^2 -608z^3 +\frac{4}{3z}\biggr)\,H_{2,2,1} +\frac{2}{3}\biggl(165 -868z +1512z^2 -1008z^3 -\frac{2}{\bar z}\biggr)\,H_{2,1,0,0} -\biggl(\frac{992}{9} -\frac{8126z}{9} \notag \\
&{} +1464z^2 -752z^3 +\frac{4}{3z}\biggr)\,H_{2,1,2} -\frac{2}{9}\bigl(21 +565z -648z^2 +432z^3\bigr)\,H_{2,1,1,0} +\frac{484z}{9}\,H_{2,1,1,1} +8\bigl(12 -13z\bigr)\,H_{6} \notag \\
&{} -\frac{16}{3}\bigl(20 -17z\bigr)\,H_{5,0} -\frac{8}{3}\bigl(209 -229z\bigr)\,H_{5,1} +\frac{4}{3}\bigl(13 +2z\bigr)\,H_{4,0,0} +\frac{4}{3}\bigl(171 -172z\bigr)\,H_{4,2} +\frac{8}{3}\bigl(96 -109z\bigr)\,H_{4,1,0} \notag \\
&{} +\frac{4}{3}\bigl(206 -219z\bigr)\,H_{4,1,1} +\frac{4}{3}\bigl(10 -7z\bigr)\,H_{3,0,0,0} -\frac{4}{3}\bigl(38 -37z\bigr)\,H_{3,3} -4\bigl(9 -19z\bigr)\,H_{3,2,0} -\frac{4}{3}\bigl(221 -194z\bigr)\,H_{3,2,1} \notag \\
&{} +\frac{4}{3}\bigl(152 -199z\bigr)\,H_{3,1,0,0} -\frac{8}{3}\bigl(13 -27z\bigr)\,H_{3,1,2} +\frac{8}{3}\bigl(59 -57z\bigr)\,H_{3,1,1,0} -\frac{4}{3}\bigl(2 -3z\bigr)\,\bigl(9H_{3,1,1,1} +43H_{2,3,1} \notag \\
&{} +18H_{2,1,3} -4H_{2,1,1,2}\bigr) -36\bar z\,H_{2,0,0,0,0} -\frac{4}{3}\bigl(19 -8z\bigr)\,H_{2,4} -\frac{4}{3}\bigl(8 -19z\bigr)\,H_{2,3,0} +\frac{8}{3}\bigl(14 -9z\bigr)\,H_{2,2,0,0} \notag \\
&{} +\frac{28}{3}\bigl(6 -11z\bigr)\,H_{2,2,2} +\frac{4}{3}\bigl(30 -37z\bigr)\,H_{2,2,1,0} +\frac{4}{3}\bigl(91 -62z\bigr)\,H_{2,2,1,1} +\frac{4}{3}\bigl(35 -44z\bigr)\,H_{2,1,0,0,0} \notag \\*
&{} -\frac{4}{3}\bigl(52 -93z\bigr)\,H_{2,1,2,0} +\frac{8}{3}\bigl(26 -35z\bigr)\,H_{2,1,2,1} +\frac{4}{3}\bigl(133 -178z\bigr)\,H_{2,1,1,0,0} -\frac{20}{3}\bigl(21 -20z\bigr)\,H_{2,1,1,1,0}\,.\label{eq:supp-2FA0}
\end{align}

\begin{align}
{\bm C}_{\mathrm{F2A},0}(z)={}& z\biggl(\frac{1909753}{1944} +\frac{178}{3}\zeta_2 -\frac{24586}{27}\zeta_3 -\frac{34517}{54}\zeta_4 +\frac{9520}{9}\zeta_5 -\frac{1108}{3}\zeta_2\zeta_3 +\frac{307}{3}\zeta_3^2 -\frac{2201}{72}\zeta_6\biggr) +\frac{z^2}{6}\bigl(3-2z\bigr)\bigl(3005\zeta_4 \notag \\*
&{} -480\zeta_5 +1062\zeta_2\zeta_3\bigr) +\frac{2}{3z}\bigl(105\zeta_3 +299\zeta_4 +30\zeta_5 +3\zeta_2\zeta_3\bigr) -\frac{2}{z^2}\bigl(60\zeta_4 -10\zeta_5 -\zeta_2\zeta_3\bigr) -\biggl[\frac{152795}{1458} -\frac{2737}{81}\zeta_2 \notag \\
&{} -\frac{3019}{27}\zeta_3 -\frac{319}{3}\zeta_4 +96\zeta_5 +\frac{88}{3}\zeta_2\zeta_3 +z\biggl(\frac{468097}{1458} -\frac{23891}{81}\zeta_2 -\frac{3878}{27}\zeta_3 +\frac{968}{3}\zeta_4 +4\zeta_5 -\frac{4}{3}\zeta_2\zeta_3\biggr) -\frac{2z^2}{3}\bigl(1260 \notag \\
&{} -788\zeta_2 -1116\zeta_3 -729\zeta_4\bigr) -\frac{4z^3}{3}\bigl(211\zeta_2 +396\zeta_3 +525\zeta_4\bigr) -\frac{12\zeta_3}{z} -\frac{20\zeta_2}{\bar z} -\frac{295\zeta_3}{3\bar z} +\frac{60\zeta_3}{\bar z^2}\biggr]\,\ln z +\biggl[\frac{14945}{162} \notag \\
&{} -\frac{70}{3}\zeta_2 -44\zeta_3 +22\zeta_4 -z\biggl(\frac{4699}{81} +\frac{15}{2}\zeta_2 -\frac{203}{3}\zeta_3 +8\zeta_4\biggr) -\frac{z^2}{6}\bigl(800 -549\zeta_2 -750\zeta_3\bigr) -\frac{61}{3}z^3\zeta_2 -146z^3\zeta_3 -\frac{10}{\bar z} \notag \\
&{} -\frac{148\zeta_2}{9\bar z} +\frac{10\zeta_2}{\bar z^2}\biggr]\,\ln^2 z +\biggl[\frac{13354}{81} +\frac{860}{27}\zeta_2 +\frac{2414}{9}\zeta_3 -10\zeta_4 -z\biggl(\frac{25904}{81} +\frac{316}{27}\zeta_2 +1368\zeta_3 -\frac{277}{6}\zeta_4\biggr) +z^2\biggl(\frac{2264}{3} \notag \\
&{} +128\zeta_2 +1781\zeta_3\biggr) -874z^3\zeta_3 -\frac{2\zeta_2}{z} +\frac{2\zeta_2}{\bar z} +\frac{10\zeta_3}{\bar z} +\frac{10\zeta_3}{\bar z^2}\biggr]\,H_{2} -\biggl[\frac{1780}{81} -\frac{44}{9}\zeta_2 -z\biggl(\frac{3407}{162} -\frac{55}{9}\zeta_2 -\frac{8}{3}\zeta_3\biggr)\biggr]\,\ln^3 z \notag \\
&{} -\biggl[\frac{9763}{81} -\frac{2}{9}\zeta_2 -\frac{232}{3}\zeta_3 +z\biggl(\frac{23839}{81} +\frac{308}{3}\zeta_2 +134\zeta_3\biggr) -\frac{1048z^2}{3} -192z^2\zeta_2 +\frac{844z^3}{3} +128z^3\zeta_2 -\frac{2}{\bar z} -\frac{2\zeta_2}{\bar z} \notag \\
&{} -\frac{2\zeta_2}{\bar z^2}\biggr]\,H_{3} +\biggl[\frac{964}{81} -\frac{218}{9}\zeta_2 +\frac{8}{3}\zeta_3 +z\biggl(\frac{27293}{81} +\frac{1070}{9}\zeta_2 -\frac{140}{3}\zeta_3\biggr) -616z^2 -48z^2\zeta_2 +\frac{844z^3}{3} +32z^3\zeta_2 \notag \\
&{} +\frac{20}{\bar z}\biggr]\,H_{2,0} +\biggl[\frac{172}{3} -\frac{146}{3}\zeta_2 -\frac{32}{3}\zeta_3 -z\biggl(\frac{2491}{27} -\frac{590}{3}\zeta_2 +\frac{208}{3}\zeta_3\biggr) +\frac{800z^2}{3} -193z^2\zeta_2 +66z^3\zeta_2 -\frac{20}{z}\biggr]\,H_{2,1} \notag \\
&{} +\frac{\bar z}{54}\,\bigl(121\ln^4 z +2448H_{5,0} -1008H_{4,0,0} -1728H_{3,0,0,0} -1008H_{2,1,0,0,0}\bigr) +\biggl(\frac{3556}{27} +\frac{176}{3}\zeta_2 +\frac{1139z}{9} \notag \\
&{} -\frac{196}{3}z\zeta_2 -447z^2 +\frac{650z^3}{3}\biggr)\,H_{4} -\biggl(\frac{874}{27} +4\zeta_2 -\frac{1021z}{27} -12z\zeta_2 -198z^2 +176z^3 +\frac{296}{9\bar z} -\frac{20}{\bar z^2}\biggr)\,H_{3,0} \notag \\
&{} -\biggl(\frac{701}{27} -\frac{80}{3}\zeta_2 +\frac{1795z}{27} +\frac{80}{3}z\zeta_2 -99z^2 +\frac{122z^3}{3} +\frac{1}{3\bar z}\biggr)\,H_{3,1} -\biggl(\frac{3218}{27} -\frac{8}{3}\zeta_2 +\frac{1732z}{27} +\frac{4}{3}z\zeta_2 \notag \\
&{} -249z^2 +\frac{122z^3}{3} -\frac{296}{9\bar z} +\frac{20}{\bar z^2}\biggr)\,H_{2,0,0} -\biggl(\frac{58}{27} -16\zeta_2 -\frac{706z}{9} +\frac{64}{3}z\zeta_2 +392z^2 -176z^3 +\frac{2}{\bar z}\biggr)\,H_{2,2} \notag \\
&{} +\biggl(\frac{115}{27} +\frac{16}{3}\zeta_2 -\frac{131z}{3} +10z\zeta_2 +293z^2 -\frac{406z^3}{3} -\frac{2}{z} +\frac{1}{3\bar z}\biggr)\,H_{2,1,0} +\frac{8}{9}\bigl(12\zeta_2 +23z -12z\zeta_2\bigr)\,H_{2,1,1} \notag \\
&{} -\frac{2}{9}\bigl(616 -733z\bigr)\,H_{5} +\frac{1}{9}\bigl(154 -880z -45z^2 +594z^3\bigr)\,H_{4,0} +\frac{4}{9}\bigl(77 -426z +540z^2 -360z^3\bigr)\,H_{4,1} \notag \\
&{} +\frac{1}{9}\bigl(572 -122z +45z^2 -594z^3\bigr)\,H_{3,0,0} -\frac{2}{9}\biggl(140 -746z +864z^2 -576z^3 +\frac{9}{\bar z} +\frac{9}{\bar z^2}\biggr)\,H_{3,2} \notag \\
&{} +\frac{2}{9}\bigl(195 -82z -216z^2 +144z^3\bigr)\,H_{3,1,0} -\frac{4}{9}\bigl(11 -65z\bigr)\,H_{3,1,1} +\frac{4}{9}\bigl(143 -125z\bigr)\,H_{2,0,0,0} -\frac{2}{9}\biggl(58 +239z -216z^2 \notag \\
&{} +144z^3 -\frac{9}{\bar z} -\frac{9}{\bar z^2}\biggr)\,H_{2,3} +\frac{4}{9}\bigl(25 -129z +432z^2 -288z^3\bigr)\,H_{2,2,0} -\frac{1}{9}\bigl(354 -1226z +1737z^2 -594z^3\bigr)\,H_{2,2,1} \notag \\
&{} -\frac{2}{3}\bigl(62 -227z +360z^2 -240z^3\bigr)\,H_{2,1,0,0} +\frac{1}{9}\bigl(352 -1746z +1737z^2 -594z^3\bigr)\,H_{2,1,2} +\frac{2}{9}\bigl(5 +144z\bigr)\,H_{2,1,1,0} \notag \\
&{} +\frac{8}{3}\bigl(43 -48z\bigr)\,H_{5,1} -\frac{2}{3}\bigl(68 -79z\bigr)\,H_{4,2} -\frac{16}{3}\bigl(13 -14z\bigr)\,H_{4,1,0} -\frac{4}{3}\bigl(40 -43z\bigr)\,H_{4,1,1} +\frac{4}{3}\bigl(11 -13z\bigr)\,H_{3,3} \notag \\
&{} +\frac{2}{3}\bigl(26 -43z\bigr)\,H_{3,2,0} +\frac{4}{3}\bigl(47 -42z\bigr)\,H_{3,2,1} -\frac{4}{3}\bigl(42 -53z\bigr)\,H_{3,1,0,0} -\frac{2}{3}\bigl(12 -5z\bigr)\,H_{3,1,2} -2\bigl(10 -7z\bigr)\,H_{3,1,1,0} \notag \\
&{} +\frac{2}{3}\bigl(6 -7z\bigr)\,H_{2,4} +\frac{2}{3}\bigl(18 -19z\bigr)\,H_{2,3,0} +\frac{4}{3}\bigl(13 -25z\bigr)\,H_{2,3,1} -\frac{4}{3}\bigl(2 -3z\bigr)\,H_{2,2,0,0} -\frac{2}{3}\bigl(10 -19z\bigr)\,H_{2,2,2} \notag \\
&{} -\frac{2}{3}\bigl(21 -40z\bigr)\,H_{2,2,1,0} -\frac{2}{3}\bigl(40 -31z\bigr)\,H_{2,2,1,1} +\frac{2}{3}\bigl(2 -17z\bigr)\,H_{2,1,3} +\frac{34}{3}\bigl(1 -2z\bigr)\,H_{2,1,2,0} -\frac{8}{3}\bigl(6 -5z\bigr)\,H_{2,1,2,1} \notag \\*
&{} -\frac{2}{3}\bigl(38 -61z\bigr)\,H_{2,1,1,0,0} -\frac{4}{3}\bigl(2 -z\bigr)\,H_{2,1,1,2} +\frac{4}{3}\bigl(26 -21z\bigr)\,H_{2,1,1,1,0}\,.\label{eq:supp-F2A0}
\end{align}

\begin{align}
{\bm C}_{\mathrm{2Ff},0}(z)={}& z\biggl(\frac{341}{36} +\frac{2243}{27}\zeta_2 -\frac{1168}{9}\zeta_3 -\frac{111}{2}\zeta_4 +236\zeta_5 -\frac{68}{9}\zeta_2\zeta_3\biggr) +288z^2\zeta_4 -192z^3\zeta_4 +\frac{80\zeta_3}{3z} +\frac{48\zeta_4}{z} -\frac{40\zeta_4}{z^2} \notag \\*
&{} +\biggl[\frac{991}{54} -18\zeta_2 -\frac{208}{3}\zeta_3 +\frac{92}{3}\zeta_4 -z\biggl(\frac{75527}{324} -90\zeta_2 -\frac{610}{3}\zeta_3 +\frac{124}{3}\zeta_4\biggr) +\frac{8z^2}{3}\bigl(82 -51\zeta_2 -132\zeta_3\bigr) +\frac{272}{3}z^3\zeta_2 \notag \\
&{} +192z^3\zeta_3 +\frac{20\zeta_2}{3\bar z} +\frac{24\zeta_3}{\bar z} -\frac{20\zeta_3}{\bar z^2}\biggr]\,\ln z +\biggl[\frac{607}{36} +\frac{70}{9}\zeta_2 +\frac{34}{3}\zeta_3 -z\biggl(\frac{301}{108} +36\zeta_2 +\frac{2}{3}\zeta_3\biggr) -32z^2 +64z^2\zeta_2 \notag \\
&{} -32z^3\zeta_2 -\frac{10}{3\bar z} -\frac{4\zeta_2}{\bar z} +\frac{10\zeta_2}{3\bar z^2}\biggr]\,\ln^2 z +\biggl[\frac{2932}{81} -\frac{64}{9}\zeta_2 +\frac{596}{9}\zeta_3 -z\biggl(\frac{13444}{81} -\frac{1246}{27}\zeta_2 +\frac{704}{9}\zeta_3\biggr) +\frac{464z^2}{3}\biggr]\,H_{2} \notag \\
&{} +\frac{2}{27}\bigl(1 +31z -18z\zeta_2\bigr)\,\ln^3 z -\biggl(\frac{3182}{81} -\frac{4}{3}\zeta_2 +46z +\frac{56}{9}z\zeta_2 -72z^2 +\frac{272z^3}{3}\biggr)\,H_{3} -\frac{4}{27}\biggl(44 +84\zeta_2 \notag \\
&{} -750z -156z\zeta_2 +918z^2 -612z^3 -\frac{45}{\bar z}\biggr)\,H_{2,0} -\frac{4}{81}\biggl(15 +504\zeta_2 +337z -1008z\zeta_2 -1296z^2 +\frac{135}{z}\biggr)\,H_{2,1} \notag \\
&{} -\frac{2\bar z}{9}\,\bigl(5\ln^4 z -\ln^5 z -44H_{2,0,0,0}\bigr) +\biggl(\frac{1106}{27} +\frac{2650z}{27} -224z^2 +128z^3\biggr)\,H_{4} -\frac{2}{27}\biggl(326 +181z -1296z^2 +864z^3 \notag \\
&{} +\frac{108}{\bar z} -\frac{90}{\bar z^2}\biggr)\,H_{3,0} -\frac{4}{27}\bigl(52 +45z -432z^2 +432z^3\bigr)\,H_{3,1} -\frac{4}{9}\biggl(23 +142z -288z^2 +144z^3 -\frac{18}{\bar z} +\frac{15}{\bar z^2}\biggr)\,H_{2,0,0} \notag \\
&{} +\frac{4}{27}\bigl(127 -122z -648z^2 +432z^3\bigr)\,H_{2,2} -\frac{2}{27}\bigl(160 -167z -432z^2\bigr)\,H_{2,1,0} -\frac{4}{3}\bigl(3 -z\bigr)\,H_{2,1,1} \notag \\
&{} -\frac{4}{9}\bigl(112 -131z\bigr)\,H_{5} +\frac{8}{9}\bigl(13 -19z\bigr)\,\bigl(H_{4,0} +2H_{3,0,0}\bigr) +\frac{4}{9}\bigl(28 -61z\bigr)\,H_{4,1} -\frac{4}{9}\bigl(32 -77z\bigr)\,H_{3,2} \notag \\
&{} +\frac{4}{9}\bigl(35 -51z\bigr)\,H_{3,1,0} -\frac{4}{9}\bigl(4 -33z\bigr)\,H_{3,1,1} +\frac{4}{9}\bigl(2 +15z\bigr)\,H_{2,3} -\frac{8}{9}\bigl(21 -34z\bigr)\,H_{2,2,0} -\frac{88z}{9}\,\bigl(H_{2,2,1} +H_{2,1,1,1}\bigr) \notag \\*
&{} +\frac{20}{3}\bigl(1 -3z\bigr)\,H_{2,1,0,0} +\frac{8}{9}\bigl(22 -37z\bigr)\,H_{2,1,2} -\frac{8}{9}\bigl(21 -40z\bigr)\,H_{2,1,1,0}\,,\notag\\
{\bm C}_{\mathrm{FAf},0}(z)={}& -\biggl[z\biggl(\frac{142883}{486} +30\zeta_2 -\frac{2842}{27}\zeta_3 -\frac{7}{27}\zeta_4 +\frac{916}{9}\zeta_5 +\frac{56}{3}\zeta_2\zeta_3\biggr) +4z^2\bigl(3-2z\bigr)\bigl(12\zeta_4 -5\zeta_2\zeta_3\bigr) +\frac{1}{3z}\bigl(12\zeta_3 +69\zeta_4 \notag \\*
&{} -80\zeta_5 -8\zeta_2\zeta_3\bigr) -\frac{4}{3z^2}\bigl(12\zeta_4 -10\zeta_5 -\zeta_2\zeta_3\bigr)\biggr] +\biggl[\frac{5987}{729} -\frac{412}{81}\zeta_2 +\frac{80}{9}\zeta_3 -\frac{34}{3}\zeta_4 +z\biggl(\frac{48301}{729} -\frac{3302}{81}\zeta_2 -\frac{398}{3}\zeta_3 \notag \\
&{} +\frac{266}{3}\zeta_4\biggr) -\frac{4z^2}{3}\bigl(82 -51\zeta_2 -192\zeta_3 +234\zeta_4\bigr) -\frac{8z^3}{3}\bigl(17\zeta_2 +36\zeta_3 -90\zeta_4\bigr) -\frac{8\zeta_3}{z} -\frac{8\zeta_2}{3\bar z} -\frac{32\zeta_3}{3\bar z} +\frac{8\zeta_3}{\bar z^2}\biggr]\,\ln z \notag \\
&{} -\biggl[\frac{1763}{81} -4\zeta_2 -z\biggl(\frac{2705}{81} +\frac{37}{3}\zeta_2 -\frac{52}{3}\zeta_3\biggr) +4z^2\bigl(1 +8\zeta_2 -13\zeta_3\bigr) -16z^3\zeta_2 +40z^3\zeta_3 -\frac{4}{3\bar z} -\frac{16\zeta_2}{9\bar z} +\frac{4\zeta_2}{3\bar z^2}\biggr]\,\ln^2 z \notag \\
&{} -\biggl[\frac{2894}{81} -\frac{100}{27}\zeta_2 +\frac{416}{9}\zeta_3 +z\biggl(\frac{5470}{81} +\frac{560}{27}\zeta_2 +\frac{260}{3}\zeta_3\biggr) +\frac{112z^2}{3} -340z^2\zeta_3 +200z^3\zeta_3 -\frac{4\zeta_2}{3z} +\frac{4\zeta_2}{3\bar z} \notag \\
&{} -\frac{40\zeta_3}{3\bar z} +\frac{20\zeta_3}{3\bar z^2}\biggr]\,H_{2} +\frac{1}{81}\bigl(578 -72\zeta_2 -683z +126z\zeta_2\bigr)\,\ln^3 z +\biggl(\frac{2188}{81} -\frac{32}{9}\zeta_2 +\frac{1730z}{27} +4z\zeta_2 -36z^2 \notag \\
&{} +\frac{136z^3}{3} -\frac{4}{3\bar z} +\frac{8\zeta_2}{3\bar z} -\frac{4\zeta_2}{3\bar z^2}\biggr)\,H_{3} +\frac{2}{81}\biggl(73 +306\zeta_2 -814z -522z\zeta_2 +1134z^2 -1836z^3 -\frac{108}{\bar z}\biggr)\,H_{2,0} \notag \\
&{} -\frac{4}{27}\biggl(42 -81\zeta_2 +559z -45z\zeta_2 -54z^2 +459z^2\zeta_2 -270z^3\zeta_2 -\frac{18}{z}\biggr)\,H_{2,1} -\frac{2\bar z}{27}\,\bigl(11\ln^4 z +156H_{2,0,0,0}\bigr) \notag \\
&{} -\frac{8}{27}\bigl(65 +185z -378z^2 +216z^3\bigr)\,H_{4} +\frac{2}{27}\biggl(98 +571z -1188z^2 +432z^3 +\frac{48}{\bar z} -\frac{36}{\bar z^2}\biggr)\,H_{3,0} \notag \\
&{} +\frac{2}{27}\bigl(82 +227z -432z^2 +432z^3\bigr)\,H_{3,1} +\frac{2}{27}\biggl(202 -103z -324z^2 +432z^3 -\frac{48}{\bar z} +\frac{36}{\bar z^2}\biggr)\,H_{2,0,0} -\frac{2}{27}\biggl(130 -93z \notag \\
&{} -648z^2 +432z^3 -\frac{18}{\bar z}\biggr)\,H_{2,2} +\frac{4}{27}\biggl(26 -54z -108z^2 +\frac{9}{z}\biggr)\,H_{2,1,0} -\frac{4z}{9}\,\bigl(44H_{2,1,1} -15H_{2,1,0,0}\bigr) +\frac{8}{9}\bigl(28 -37z\bigr)\,H_{5} \notag \\
&{} -\frac{4}{9}\bigl(7 -40z +117z^2 -90z^3\bigr)\,H_{4,0} -\frac{4}{9}\bigl(14 -33z\bigr)\,H_{4,1} -\frac{4}{9}\bigl(26 -11z -117z^2 +90z^3\bigr)\,H_{3,0,0} +\frac{4}{9}\biggl(19 -37z \notag \\
&{} -\frac{6}{\bar z} +\frac{3}{\bar z^2}\biggr)\,H_{3,2} -\frac{4}{9}\bigl(21 -29z\bigr)\,H_{3,1,0} +\frac{4}{9}\bigl(2 -11z\bigr)\,H_{3,1,1} -\frac{4}{9}\biggl(4 +5z -\frac{6}{\bar z} +\frac{3}{\bar z^2}\biggr)\,H_{2,3} +\frac{4}{9}\bigl(17 -30z\bigr)\,H_{2,2,0} \notag \\*
&{} +\frac{4z}{9}\bigl(76 -153z +90z^2\bigr)\,H_{2,2,1} -\frac{4}{9}\bigl(22 +24z -153z^2 +90z^3\bigr)\,H_{2,1,2} +\frac{4}{9}\bigl(20 -39z\bigr)\,H_{2,1,1,0}\,,\notag\\
{\bm C}_{\mathrm{F2f},0}(z)={}& z\biggl(\frac{9517}{486} +\frac{8}{9}\zeta_3\biggr) +\frac{2}{729}\bigl(562 -216\zeta_3 -1327z +216z\zeta_3\bigr)\,\ln z +\frac{2}{81}\bigl(32 +7z\bigr)\,\ln^2 z +\frac{4}{81}\bigl(49 +156z\bigr)\,H_{2} \notag \\*
&{} -\frac{4}{81}\bigl(10 -7z\bigr)\,\ln^3 z -\frac{32}{81}\bigl(3 +10z\bigr)\,H_{3} +\frac{8}{27}\bigl(3 +16z\bigr)\,H_{2,1} +\frac{2\bar z}{27}\,\ln^4 z +\frac{8z}{27}\,\bigl(5H_{4} -6H_{3,1} +6H_{2,1,1}\bigr)\,.\label{eq:supp-2Ff0}
\end{align}

The coefficients of $L$ in Eq.~\eqref{eq:sm-three} are,
\begin{align}
{\bm C}_{\mathrm{3F},1}(z)={}& \frac{z}{8}\bigl(1001 +136\zeta_2 -248\zeta_3 -820\zeta_4 -2016\zeta_5 +1056\zeta_2\zeta_3 +4032z\zeta_4 -2688z^2\zeta_4\bigr) \notag \\*
&{} -\frac{1}{4}\Bigl[331 +280\zeta_2 -600\zeta_3 -44\zeta_4 +z\bigl(445 -608\zeta_2 +328\zeta_3 +44\zeta_4\bigr) -256z^2 -384z^2\zeta_2 +512z^3\zeta_2\Bigr]\,\ln z \notag \\
&{} +\frac{1}{2}\Bigl[51 -12\zeta_2 -104\zeta_3 -z\bigl(83 -84\zeta_2 -80\zeta_3\bigr) +96z^2 -144z^2\zeta_2 +96z^3\zeta_2\Bigr]\,\ln^2 z +2\Bigl[45 +16\zeta_2 -48\zeta_3 +z\bigl(39 \notag \\
&{} +22\zeta_2 +88\zeta_3\bigr) -16z^2\Bigr]\,H_{2} +\frac{1}{3}\bigl(54 -53z +8z\zeta_2\bigr)\,\ln^3 z -2\bigl(31 +38\zeta_2 +72z -22z\zeta_2 +48z^2 -64z^3\bigr)\,H_{3} \notag \\
&{} +2\bigl(35 +16\zeta_2 -45z +8z\zeta_2 +96z^2 -64z^3\bigr)\,H_{2,0} -2\bigl(12 -10\zeta_2 -35z +2z\zeta_2 +48z^2\bigr)\,H_{2,1} \notag \\
&{} -\frac{1}{2}\bigl(3 -2z\bigr)\,\ln^4 z +4\bigl(18 -23z +36z^2 -24z^3\bigr)\,H_{4} -8\bigl(3 -4z\bigr)\,H_{3,0} +6\bigl(2 +15z -24z^2 +16z^3\bigr)\,H_{3,1} \notag \\
&{} -12\bigl(3 -6z +12z^2 -8z^3\bigr)\,H_{2,0,0} -2\bigl(8 +7z\bigr)\,H_{2,2} -8\bigl(2 +5z -18z^2 +12z^3\bigr)\,H_{2,1,0} +2\bigl(2 -31z\bigr)\,H_{2,1,1} \notag \\
&{} -\bar z\,\ln^5 z +16\bigl(9 -11z\bigr)\,H_{5} -8\bigl(6 -7z\bigr)\,H_{4,0} -12\bigl(20 -17z\bigr)\,H_{4,1} -8\bigl(4 -5z\bigr)\,H_{3,0,0} +12\bigl(10 -9z\bigr)\,H_{3,2} \notag \\
&{} +12\bigl(7 -9z\bigr)\,H_{3,1,0} +8\bigl(6 -5z\bigr)\,H_{3,1,1} -40\bar z\,H_{2,0,0,0} +4\bigl(10 -13z\bigr)\,H_{2,3} +8\bigl(1 +2z\bigr)\,H_{2,2,0} -8\bigl(13 -11z\bigr)\,H_{2,2,1} \notag \\*
&{} +12\bigl(1 -3z\bigr)\,H_{2,1,0,0} -24\bigl(1 -2z\bigr)\,H_{2,1,2} +4\bigl(17 -13z\bigr)\,H_{2,1,1,0} +12z\,H_{2,1,1,1}\,,\notag\\
{\bm C}_{\mathrm{2FA},1}(z)={}& -z\biggl(\frac{4151}{8} +\frac{287}{27}\zeta_2 -\frac{4978}{9}\zeta_3 +\frac{773}{3}\zeta_4 -324\zeta_5 +156\zeta_2\zeta_3 +252z\zeta_4 -168z^2\zeta_4\biggr) \notag \\*
&{} +\biggl[\frac{11509}{36} +\frac{512}{9}\zeta_2 -\frac{340}{3}\zeta_3 -\zeta_4 +z\biggl(\frac{23869}{108} -\frac{3362}{9}\zeta_2 +\frac{430}{3}\zeta_3 +\zeta_4\biggr) -384z^2 +480z^2\zeta_2 -288z^3\zeta_2\biggr]\,\ln z \notag \\
&{} -\biggl[\frac{3703}{54} +\frac{4}{3}\zeta_2 +16\zeta_3 -z\biggl(\frac{2053}{54} -\frac{91}{3}\zeta_2 +22\zeta_3\biggr) +24z^2 -36z^2\zeta_2 +24z^3\zeta_2\biggr]\,\ln^2 z \notag \\
&{} -\biggl[\frac{1484}{9} +\frac{122}{3}\zeta_2 -104\zeta_3 -z\biggl(\frac{2570}{27} -\frac{136}{3}\zeta_2 -144\zeta_3\biggr) +336z^2\biggr]\,H_{2} -\frac{1}{9}\bigl(235 -72\zeta_2 -307z +84z\zeta_2\bigr)\,\ln^3 z \notag \\
&{} +\biggl(\frac{1390}{9} +60\zeta_2 +\frac{1015z}{3} -52z\zeta_2 -480z^2 +288z^3\biggr)\,H_{3} -\frac{2}{9}\bigl(691 +108\zeta_2 +284z -1944z^2 +1296z^3\bigr)\,H_{2,0} \notag \\
&{} +\frac{2}{9}\bigl(48 -90\zeta_2 -125z +108z\zeta_2 +216z^2\bigr)\,H_{2,1} +\frac{\bar z}{9}\,\bigl(55\ln^4 z +288H_{2,0,0,0} -36H_{2,3}\bigr) -\frac{4}{3}\bigl(137 -134z +54z^2 \notag \\
&{} -36z^3\bigr)\,H_{4} +\frac{10}{3}\bigl(22 -35z\bigr)\,H_{3,0} +\frac{4}{3}\bigl(19 -72z +54z^2 -36z^3\bigr)\,H_{3,1} +\frac{2}{3}\bigl(151 -151z +108z^2 -72z^3\bigr)\,H_{2,0,0} \notag \\
&{} -\frac{2}{3}\bigl(37 -157z\bigr)\,H_{2,2} +\frac{2}{3}\bigl(19 -38z -108z^2 +72z^3\bigr)\,H_{2,1,0} +4z\,\bigl(11H_{2,1,1} -3H_{2,2,0}\bigr) -8\bigl(9 -10z\bigr)\,H_{5} \notag \\
&{} +4\bigl(12 -13z\bigr)\,H_{4,0} +4\bigl(46 -45z\bigr)\,H_{4,1} +4\bigl(1 -2z\bigr)\,\bigl(H_{3,0,0} -3H_{2,1,0,0}\bigr) -4\bigl(19 -16z\bigr)\,H_{3,2} -12\bigl(7 -8z\bigr)\,H_{3,1,0} \notag \\*
&{} -8\bigl(3 -4z\bigr)\,H_{3,1,1} +4\bigl(21 -13z\bigr)\,H_{2,2,1} +4\bigl(3 -8z\bigr)\,H_{2,1,2} -4\bigl(19 -15z\bigr)\,H_{2,1,1,0}\,,\notag\\
{\bm C}_{\mathrm{F2A},1}(z)={}& z\biggl(\frac{16540}{27} -\frac{1184}{3}\zeta_3 +\frac{316}{3}\zeta_4 +10\zeta_5 +14\zeta_2\zeta_3\biggr) -\biggl[\frac{13325}{81} -\frac{536}{9}\zeta_2 -88\zeta_3 +44\zeta_4 -z\biggl(\frac{8264}{81} +\frac{676}{9}\zeta_2 -132\zeta_3 \notag \\*
&{} +44\zeta_4\biggr) -176z^2 +264z^2\zeta_2 -176z^3\zeta_2\biggr]\,\ln z +\frac{1}{27}\bigl(1780 -396\zeta_2 -1813z +540z\zeta_2\bigr)\,\ln^2 z +\frac{2}{27}\Bigl[723 +162\zeta_2 \notag \\
&{} -324\zeta_3 +z\bigl(526 +72\zeta_2 +405\zeta_3\bigr) +2376z^2\Bigr]\,H_{2} -\frac{2\bar z}{27}\,\bigl(121\ln^3 z +216H_{4,0} +432H_{4,1} -216H_{3,0,0} -108H_{3,2}\bigr) \notag \\
&{} -\frac{8}{9}\bigl(67 +9\zeta_2 +145z -9z\zeta_2 -297z^2 +198z^3\bigr)\,H_{3} +\frac{8}{9}\bigl(67 +9\zeta_2 +62z -9z\zeta_2 -297z^2 +198z^3\bigr)\,H_{2,0} \notag \\
&{} +\frac{2z}{9}\bigl(152 -9\zeta_2\bigr)\,H_{2,1} +\frac{4}{3}\bigl(55 -63z\bigr)\,H_{4} -\frac{2}{3}\bigl(33 -58z\bigr)\,H_{3,0} -\frac{44}{3}\bigl(1 -2z\bigr)\,H_{3,1} -\frac{2}{3}\bigl(77 -68z\bigr)\,H_{2,0,0} \notag \\
&{} +\frac{4}{3}\bigl(13 -37z\bigr)\,H_{2,2} -\frac{4}{3}\bigl(2 -15z\bigr)\,H_{2,1,0} +24\bar z\,H_{3,1,0} -8\bar z\,H_{2,3} -2\bigl(8 -5z\bigr)\,H_{2,2,1} +8\bar z\,H_{2,1,0,0} +2z\,H_{2,1,2} \notag \\*
&{} +4\bigl(4 -3z\bigr)\,H_{2,1,1,0}\,,\notag\\
{\bm C}_{\mathrm{2Ff},1}(z)={}& z\biggl(\frac{221}{4} +\frac{614}{27}\zeta_2 -\frac{484}{9}\zeta_3 +\frac{155}{3}\zeta_4\biggr) -\biggl[\frac{563}{18} +\frac{128}{9}\zeta_2 +\frac{68}{3}\zeta_3 +z\biggl(\frac{3311}{54} -\frac{548}{9}\zeta_2 -\frac{20}{3}\zeta_3\biggr) -64z^2 +96z^2\zeta_2 \notag \\*
&{} -64z^3\zeta_2\biggr]\,\ln z +\frac{1}{27}\bigl(293 +36\zeta_2 -377z +36z\zeta_2\bigr)\,\ln^2 z +\frac{4}{27}\bigl(150 -9\zeta_2 -335z +117z\zeta_2 +432z^2\bigr)\,H_{2} \notag \\
&{} +\frac{2\bar z}{9}\,\bigl(17\ln^3 z -5\ln^4 z -48H_{2,0,0}\bigr) -\frac{2}{9}\bigl(86 +267z -432z^2 +288z^3\bigr)\,H_{3} +\frac{8}{9}\bigl(19 +38z -108z^2 +72z^3\bigr)\,H_{2,0} \notag \\
&{} -\frac{4}{9}\bigl(6 -19z\bigr)\,H_{2,1} +\frac{4}{3}\bigl(20 -17z\bigr)\,H_{4} -\frac{8}{3}\bigl(5 -7z\bigr)\,H_{3,0} -\frac{4}{3}\bigl(4 -9z\bigr)\,H_{3,1} +\frac{16}{3}\bigl(2 -5z\bigr)\,H_{2,2} \notag \\*
&{} -\frac{4}{3}\bigl(5 -13z\bigr)\,H_{2,1,0} -8z\,H_{2,1,1}\,,\notag\\
{\bm C}_{\mathrm{FAf},1}(z)={}& -\frac{4z}{27}\bigl(1379 +54\zeta_2 -288\zeta_3 +90\zeta_4\bigr) +\frac{2}{81}\Bigl[1655 -360\zeta_2 -4z\bigl(170 +180\zeta_2 -81\zeta_3\bigr) -1296z^2 +1944z^2\zeta_2 \notag \\*
&{} -1296z^3\zeta_2\Bigr]\,\ln z -\frac{2}{27}\bigl(289 -36\zeta_2 -313z +54z\zeta_2\bigr)\,\ln^2 z -\frac{4}{27}\bigl(84 +187z +36z\zeta_2 +216z^2\bigr)\,H_{2} \notag \\
&{} +\frac{4\bar z}{27}\,\bigl(22\ln^3 z +63H_{2,0,0}\bigr) +\frac{16}{9}\bigl(5 +21z -27z^2 +18z^3\bigr)\,H_{3} -\frac{16}{9}\bigl(5 +10z -27z^2 +18z^3\bigr)\,H_{2,0} -\frac{176z}{9}\,H_{2,1} \notag \\*
&{} -\frac{8}{3}\bigl(5 -6z\bigr)\,H_{4} +\frac{4}{3}\bigl(3 -5z\bigr)\,H_{3,0} +\frac{8}{3}\bigl(1 -2z\bigr)\,H_{3,1} -\frac{8}{3}\bigl(2 -5z\bigr)\,H_{2,2} +\frac{8}{3}\bigl(1 -3z\bigr)\,H_{2,1,0}\,,\notag\\
{\bm C}_{\mathrm{F2f},1}(z)={}& \frac{406z}{27} -\frac{4}{81}\bigl(32 +7z\bigr)\,\ln z +\frac{4}{27}\bigl(10 -7z\bigr)\,\ln^2 z +\frac{8}{27}\bigl(3 +16z\bigr)\,H_{2} -\frac{8\bar z}{27}\,\ln^3 z -\frac{16z}{9}\,\bigl(H_{3} -H_{2,1}\bigr)\,.\label{eq:supp-3F1}
\\
\intertext{The coefficients for the double logarithm $L^2$ are,}
{\bm C}_{\mathrm{3F},2}(z)={}& 2z\bigl(18 -5\zeta_2 -\zeta_3 -18\zeta_4\bigr) -\frac{1}{2}\Bigl[102 +24\zeta_2 -144\zeta_3 -z\bigl(35 +32\zeta_2 -144\zeta_3\bigr)\Bigr]\,\ln z -\frac{9}{2}\bigl(3 -z\bigr)\,\ln^2 z \notag \\*
&{} +2\bigl(3 +2\zeta_2 +11z +12z\zeta_2\bigr)\,H_{2} +\frac{2}{3}\bigl(9 -7z\bigr)\,\ln^3 z -6\bigl(4 +z\bigr)\,H_{3} +2\bigl(9 -4z\bigr)\,H_{2,0} -4\bigl(1 +4z\bigr)\,H_{2,1} \notag \\*
&{} +2\bar z\,\bigl(\ln^4 z +8H_{3,0} +8H_{2,0,0}\bigr) -4\bigl(8 -9z\bigr)\,H_{4} +16\,H_{3,1} -8\bigl(2 -z\bigr)\,H_{2,2} -4\bigl(3 -7z\bigr)\,H_{2,1,0} -4z\,H_{2,1,1}\,,\notag\\
{\bm C}_{\mathrm{2FA},2}(z)={}& -z\biggl(\frac{303}{2} -\frac{268}{9}\zeta_2 -\frac{256}{3}\zeta_3 -4\zeta_4\biggr) +\biggl[\frac{448}{3} +\frac{8}{3}\zeta_2 -24\zeta_3 -z\biggl(\frac{1399}{18} +\frac{32}{3}\zeta_2 -24\zeta_3\biggr)\biggr]\,\ln z +\frac{1}{18}\bigl(239 -144\zeta_2 \notag \\*
&{} -344z +144z\zeta_2\bigr)\,\ln^2 z -\frac{2}{9}\bigl(33 +36\zeta_2 +299z\bigr)\,H_{2} -\bar z\,\bigl(11\ln^3 z -16H_{4} +8H_{3,0} +8H_{3,1} +8H_{2,0,0}\bigr) \notag \\*
&{} +\frac{2}{3}\bigl(62 -17z\bigr)\,H_{3} -\frac{4}{3}\bigl(31 -25z\bigr)\,H_{2,0} +\frac{2z}{3}\,\bigl(11H_{2,1} -12H_{2,1,0}\bigr) +8\,H_{2,2}\,,\notag\\
{\bm C}_{\mathrm{F2A},2}(z)={}& z\biggl(\frac{2671}{18} -44\zeta_3\biggr) -\frac{1}{27}\bigl(1780 -396\zeta_2 -1813z +396z\zeta_2\bigr)\,\ln z +\frac{11\bar z}{9}\,\bigl(11\ln^2 z -12H_{3} +12H_{2,0}\bigr) +\frac{242z}{9}\,H_{2}\,,\notag\\
{\bm C}_{\mathrm{2Ff},2}(z)={}& \frac{8z}{9}\bigl(27 -5\zeta_2 -15\zeta_3\bigr) -\frac{1}{9}\bigl(210 +24\zeta_2 -95z -24z\zeta_2\bigr)\,\ln z -\frac{1}{9}\bigl(13 -16z\bigr)\,\ln^2 z +\frac{4}{9}\bigl(3 +25z\bigr)\,H_{2} \notag \\*
&{} +\frac{2\bar z}{3}\,\bigl(3\ln^3 z +8H_{2,0}\bigr) -\frac{4}{3}\bigl(4 -z\bigr)\,H_{3} -\frac{4z}{3}\,H_{2,1}\,,\notag\\
{\bm C}_{\mathrm{FAf},2}(z)={}& -\frac{z}{9}\bigl(469 -72\zeta_3\bigr) +\frac{2}{27}\bigl(289 -36\zeta_2 -259z +36z\zeta_2\bigr)\,\ln z -\frac{4\bar z}{9}\,\bigl(11\ln^2 z -6H_{3} +6H_{2,0}\bigr) -\frac{88z}{9}\,H_{2}\,,\notag\\
{\bm C}_{\mathrm{F2f},2}(z)={}& \frac{38z}{9} -\frac{4}{27}\bigl(10 -7z\bigr)\,\ln z +\frac{4\bar z}{9}\,\ln^2 z +\frac{8z}{9}\,H_{2}\,.\label{eq:supp-3F2}
\\
\intertext{The coefficients contributing to $L^3$ read,}
{\bm C}_{\mathrm{3F},3}(z)={}& \frac{z}{6}\bigl(27 -28\zeta_2 +56\zeta_3\bigr) -\frac{1}{3}\bigl(27 -17z\bigr)\,\ln z -2\bigl(3 -2z\bigr)\,\ln^2 z +\frac{2z}{3}\,\bigl(7H_{2} -6H_{2,1}\bigr) -\frac{4\bar z}{3}\,\bigl(\ln^3 z +2H_{2,0}\bigr)\,,\notag\\
{\bm C}_{\mathrm{2FA},3}(z)={}& -\frac{11}{6}\Bigl[z\bigl(9-4\zeta_2\bigr)-4\bigl(3-2z\bigr)\,\ln z-4\bar z\,\ln^2 z+4z\,H_{2}\Bigr]\,,\notag\\
{\bm C}_{\mathrm{F2A},3}(z)={}& \frac{121}{27}\bigl(3z-2\bar z\,\ln z\bigr)\,,\notag\\
{\bm C}_{\mathrm{2Ff},3}(z)={}& \frac{1}{3}\Bigl[z\bigl(9-4\zeta_2\bigr)-4\bigl(3-2z\bigr)\,\ln z-4\bar z\,\ln^2 z+4z\,H_{2}\Bigr]\,,\notag\\
{\bm C}_{\mathrm{FAf},3}(z)={}& -\frac{44}{27}\bigl(3z-2\bar z\,\ln z\bigr)\,,\notag\\
{\bm C}_{\mathrm{F2f},3}(z)={}& \frac{4}{27}\bigl(3z-2\bar z\,\ln z\bigr)\,.\label{eq:supp-3F3}
\end{align}
For the $e_q\sum_f e_f$ term in Eq.~\eqref{eq:hard}, the color factor is given in Eq.~\eqref{eq:color} and $C_{11}^{(3)}$ takes the form,
\begin{equation}
 C_{11}^{(3)}(z)=\frac1{2z\bar z}[{\bm C}_{11}(z)-{\bm C}_{11}(\bar z)],
 \label{eq:sm-charge}
\end{equation}
where
\begin{align}
{\bm C}_{11}(z)={}& \frac{16}{3}\Biggl\{-z\bigl(12 -18\zeta_2 +110\zeta_3 -369\zeta_4 -80\zeta_5 -48\zeta_2\zeta_3 +96\zeta_3^2 +164\zeta_6 +420z^2\zeta_4 +48z^2\zeta_2\zeta_3\bigr) \notag \\*
&{} +6z\Bigl[4 -15\zeta_2 -10\zeta_3 +20\zeta_4 +40\zeta_5 +4\zeta_2\zeta_3 -2z\bigl(6 -29\zeta_2 +13\zeta_3 -6\zeta_4\bigr) -52z^2\zeta_2 -32z^2\zeta_4\Bigr]\,\ln z \notag \\
&{} -3z\bigl(13 -4\zeta_2 +8\zeta_3 -20z +21z\zeta_2 -20z^2\zeta_2 -8z^2\zeta_3\bigr)\,\ln^2 z -6\Bigl[5 -\zeta_2 -29z -34z\zeta_3 \notag \\
&{} +2z^2\bigl(16 -4\zeta_2 +21\zeta_3\bigr) -8z^3\zeta_3\Bigr]\,H_{2} +6z\bigl(15 -4\zeta_2 +20\zeta_3 -58z +12z\zeta_2 +52z^2 -8z^2\zeta_2\bigr)\,H_{3} \notag \\
&{} -12\bar z\bigl(1 +13z -26z^2\bigr)\,H_{2,0} -6\Bigl[4 -z\bigl(31 -10\zeta_2 +20\zeta_3\bigr) +20z^2 -18z^2\zeta_2 +8z^3\zeta_2\Bigr]\,H_{2,1} \notag \\
&{} -6z\bigl(4 -21z +20z^2\bigr)\,H_{4} -12z\bigl(3 -4z\bigr)\,H_{3,0} +6z\bigl(18 -4\zeta_2 -31z +20z^2\bigr)\,H_{3,1} \notag \\
&{} +6z\bigl(10 -29z +20z^2\bigr)\,H_{2,0,0} -6\bigl(1 +8z^2\bigr)\,H_{2,2} +6\bigl(1 -18z +39z^2 -20z^3\bigr)\,H_{2,1,0} \notag \\
&{} -24z\zeta_2\,H_{2,1,1} +12z\bar z\bigl(1 +4z\bigr)\,\bigl(H_{4,0} -H_{3,0,0}\bigr) -24z\bar z\bigl(1 -2z\bigr)\,\bigl(H_{4,1} -H_{3,2} +H_{2,2,0} -H_{2,1,0,0}\bigr) \notag \\*
&{} -12z\bar z\bigl(5 -4z\bigr)\,\bigl(H_{2,2,1} -H_{2,1,2}\bigr) -24z\,\bigl(H_{3,2,1} -H_{3,1,2} +H_{2,1,2,1} -H_{2,1,1,2}\bigr)\Biggr\}\,.\label{eq:supp-charge}
\end{align}
\end{document}